\documentclass[fleqn,usenatbib]{mnras}
\usepackage[T1]{fontenc}

\DeclareRobustCommand{\VAN}[3]{#2}
\let\VANthebibliography\thebibliography
\def\thebibliography{\DeclareRobustCommand{\VAN}[3]{##3}\VANthebibliography}

\usepackage{graphicx}	% Including figure files
\usepackage{amsmath}	% Advanced maths commands
\usepackage{amssymb}
\usepackage[flushleft]{threeparttable}
\usepackage{hyperref}
\usepackage{subfigure}
\usepackage{xspace}

\newcommand{\kms}{\mbox{km s$^{-1}$}}
\newcommand{\vlos}{V_{\rm los}}
\newcommand{\vsys}{V_{\rm sys}}
\newcommand{\SBunit}{\mbox{mag arcsec$^{-2}$}}

\newcommand{\unsim}{\ensuremath{{\sim}}}

\def\degr{\hbox{$^\circ$}}
\def\arcmin{\hbox{$^\prime$}}
\def\arcsec{\hbox{$^{\prime\prime}$}}

\def\aFe{\hbox{[$\alpha/\rm Fe$]}}
\defcitealias{Hau1999}{H99}

\title[Echoes from the past: NGC~2865]{Echoes from the past: The Chemo-dynamics of a core-shell remnant galaxy, NGC~2865}

\author[Alabi et al.]{
Adebusola B. Alabi,$^{1}$\thanks{E-mail: abbgstar@gmail.com }
S. Ilani Loubser,$^{1,2}$
\\
$^{1}$Centre for Space Research, North-West University, Potchefstroom Campus, 2520, South Africa\\
$^{2}$National Institute for Theoretical and Computational Sciences (NITheCS), Potchefstroom 2520, South Africa\\
\
}

\date{Accepted XXX. Received YYY; in original form ZZZ}

\pubyear{\the\year{}}

\begin{document}
\label{firstpage}
\pagerange{\pageref{firstpage}--\pageref{lastpage}}
\maketitle

% Abstract of the paper
\begin{abstract}
Understanding the assembly history of present-day galaxies remains a key challenge in galaxy formation. We combine wide-field VLT/\textsc{muse} integral-field spectroscopy out to $4.8\,R_{\rm e}$ ($\sim 10$~kpc) with \textit{HST}/\textsc{acs} imaging, full-spectrum stellar population fitting, and Bayesian Jeans Anisotropic Modelling (JAM) to trace the evolutionary path of NGC~2865, which hosts a co-rotating central kinematic component (CKC) and outer stellar shells. We uncover three distinct chemo-dynamical regimes in NGC~2865: (1)~a fast, co-rotating nuclear CKC ($r < 0.3\,R_{\rm e}$) with a central velocity-dispersion drop ($\sigma \sim 160~\mathrm{km\,s^{-1}}$), co-spatial H$\alpha$ emission, young light-weighted ages ($1\text{--}2$~Gyr), super-solar metallicity ($[\mathrm{Z/H}] = +0.17$~dex), and near-solar $[\alpha/\mathrm{Fe}] = +0.03$~dex; (2)~an ancient ($\sim 10.1$~Gyr), high-dispersion ($\sigma \sim 168~\mathrm{km\,s^{-1}}$), sub-solar ($[\mathrm{Z/H}] = -0.37$~dex), $\alpha$-enhanced ($+0.19$~dex) host spheroid; and (3)~an ancient ($\sim 10.1$~Gyr), dynamically cold ($\sigma = 77.7~\mathrm{km\,s^{-1}}$), metal-poor ($[\mathrm{Z/H}] = -1.32$~dex) northeast shell caustic at $4.8\,R_{\rm e}$. Our JAM modelling confirms a Chabrier-like IMF ($\alpha_{\rm IMF} \sim 0.77$) and a dark matter fraction rising from $28.1\%$ ($\le 1\,R_{\rm e}$) to $73.1\%$ ($\le 4.8\,R_{\rm e}$). Combining photometric shell excess light with kinematic scale estimators ($S_{0.5} = 94.9~\mathrm{km\,s^{-1}}$) yields a progenitor stellar mass of $M_{*,\mathrm{sat}} \sim (4.7\text{--}7.1) \times 10^9\,M_\odot$, establishing an intermediate wet minor merger ($\mu_{\mathrm{baryonic}} \sim 1:14\text{--}1:7$) $4\text{--}7$~Gyr ago. In this framework, dissipative gas funnelled centrally to power an extended, self-enriched post-starburst CKC, while collisionless satellite stars phase-wrapped into unrelaxed outer shell caustics.
\end{abstract}


%%%%%%%%%%%%%%%%% BODY OF PAPER %%%%%%%%%%%%%%%%%%
\section{Introduction}
A major expectation of the hierarchical formation of structures, on galactic scales, is the presence of merger and/or interaction artefacts in nearby, present-day galaxies \citep{White1978}. Examples of such artefacts from deep photometric studies and cosmological surveys include stellar plumes, arcs, loops, polar rings, shells \citep{Matlas2015}, mostly seen in galaxy outskirts and as faint extensions of the main stellar body. Observational imprints of the gravitational build-up of structures are also present at the core of galaxies. For example, results from parametric, photometric decompositions of galaxies have unearthed distinct components which are well-explained by the two-phase galaxy formation paradigm \citep{Oser2010, RodriguezGomez2016}, where the central core formed \textit{in-situ}, via dissipational collapse and the outer stellar bulk formed \textit{ex-situ} and is built up mostly via late merger and accretion events \citep{Fisher2011,Huang2013,Richard2014}. Definitely, the most convincing evidence is from spectroscopy, particularly, integral field unit (IFU) spectroscopy, where nearby galaxies, including those without the usual artefacts from photometry, have been found to host distinct kinematic components in their cores \citep{Emsellem2014, Johnston2016}.

Kinematically distinct components (KDCs)\footnote{KDC, here and throughout this text, refers to all the other variants of the phrase including kinematically decoupled cores, kinematically peculiar core and decoupled core kinematics.} are central substructures in velocity phase-space (where the dynamical timescales are significantly longer than the phase-mixing timescales, unlike the case of position phase-space, i.e. photometry, hence these substructures persist longer than their photometric counterparts \citep{Helmi1999, Helmi2003, McMillan2008, Klement2010}. In the seminal long-slit studies of NGC~5813 by \citet{Efs1980, Efs1982}, the authors reported the peculiar nature of the kinematic profile of the galaxy such that it showed contrasting features within and without the innermost \unsim$3$\arcsec. Later works, based on observational data with improved spatial resolution and signal-to-noise ratio (SNR) constraints, showed the substantial prevalence (\unsim$7$ and \unsim$11$ per cent in the ATLAS$^{\rm 3D}$ survey \citep{Krajnovic2011} and the SAMI survey \citep{vdSande2021}, respectively), diversity (slightly misaligned, counter-rotating or co-rotating, see \citet{Krajnovic2011} for more details) and scales (large, kpc-scale or small, i.e., \unsim$100$~pc and compact) of KDCs in representative samples of nearby early-type galaxies (ETGs). 

Decoupling has been reported to extend beyond the kinematic properties \citep{Silchenko1992, Silchenko1998, Mehlert1998, McDermid2006}. Notably, several galaxies hosting KDCs--particularly, fast-rotating hosts with compact cores--exhibit significant chemical differentiation between their cores and outer parts in age, metallicity, and $\alpha$--element abundance ratio (\aFe). This disparity implies distinct formation epochs, timescales, evolutionary pathways, or varying gas-richness in the progenitor materials. In contrast, large, kpc-scale KDCs, which are predominantly found in slowly-rotating galaxies, rarely display significant chemical differentiation. This homogeneity suggests a relatively early formation or a gas-poor formation. Results from studies which employ the spectral decomposition technique to study galaxies with counter-rotating KDCs \citep[e.g.,][]{Coccato2013,Johnston2013,Katkov2016,Mitzkus2017} show that the cores are always mostly populated by stars that are younger and more metal-poor compared with the rest of the galaxy. However, the nature of the link between the chemical and kinematic properties in co-rotating KDCs is not firmly established, as only a few of them have been studied in the literature, e.g., IC~4051 \citep{Mehlert1998} and NGC~2865 (\citealp[hereafter, \citetalias{Hau1999}]{Hau1999}; \citealp{Reda2007}), but with long-slit data.  

NGC~2865 is a nearby ($D = 37.8\,\mathrm{Mpc}$), relatively isolated early-type galaxy that hosts a well-defined, co-rotating central kinematic component (CKC)\footnote{The central kinematic component (CKC) in NGC~2865 has historically been referred to as a kinematically decoupled/distinct core in the literature \citep[e.g.,][]{Hau1999, Reda2007, Carlsten2017}, particularly in earlier long-slit studies pre-dating the ATLAS$^{\rm 3D}$ survey. However, within the modern IFU classification framework of \citet{Krajnovic2011}, this feature corresponds to a 2M (``two maxima'') signature characterised by a central velocity-dispersion depression flanked by two off-centre dispersion maxima along the major axis. Because 2M features are empirical morphologies derived from single-component, luminosity-weighted line-of-sight velocity distributions, they do not uniquely constrain underlying kinematic subcomponents. While kinematic decomposition has revealed an embedded counter-rotating core in the 2M galaxy NGC~4494 \citep{Coccato2024}, NGC~2865 exhibits a co-rotating central signature where velocity-space overlap is likely to make multi-component decomposition strongly degenerate. We therefore adopt the neutral, model-independent designation CKC to avoid over-interpreting our single-component kinematics.} and a prominent system of faint stellar shells in the outskirts. The observed presence of stellar shells (and the CKC) makes this galaxy a prime laboratory to study the effects of physical processes such as galaxy mergers, interactions and gas accretion which are thought to produce such features \citep{Hernquist1988, Moody2014, Pop2017, Pop2018}. Uncharacteristically for an early-type galaxy, it harbours a remarkably rich multiphase interstellar medium. Its outer regions host an extensive reservoir of neutral ($M_{\text{HI}} = 1.2 \times 10^9 \, M_{\odot}$; \citealt{Schiminovich1995}) and molecular gas ($M_{\text{H}_2} \lesssim 1.5\text{--}2.0 \times 10^8 \, M_{\odot}$; \citealt{Georgakakis2000}). Furthermore, the ionised gas co-rotates with the stellar core in the central regions (\citetalias{Hau1999}) and becomes kinematically misaligned at larger radii \citep{Rampazzo2007}. NGC~2865 has an X-ray luminosity of $\unsim10^{39}\text{--}10^{40} \text{ erg s}^{-1}$ that is dominated by emissions from discrete stellar sources --low-mass X-ray binaries-- with a low $\text{log}(L_X / L_B)$ ratio of \unsim$-2.8$, typical of recent merger remnants where the hot interstellar gas has been blown out during the merger event \citep{Osullivan2001, Sansom2006}. \citet{Sadler2002} ruled  out the presence of a radio-loud active galactic nucleus in NGC~2865 via the detection of weak central radio continuum emission most likely powered by star formation. \citet{Rampazzo2007} found evidence for a recent galaxy-wide rejuvenation in NGC~2865 from GALEX (\textit{Galaxy Evolution Explorer}) UV imaging with an integrated star formation rate (SFR) $\unsim 0.05\text{--}0.10 \text{ M}_\odot \text{ yr}^{-1}$. Metal-rich and intermediate age globular clusters have also been found in star-forming regions that are co-spatial with the low-density tidal debris in the galaxy outskirts, possibly formed in-situ \citep{Sikkema2006, Salinas2015}. \citet{Schiminovich1995} reported evidence for the presence of a large dark matter halo around NGC~2865, where they used the cold gas as dynamical tracers (and assuming circular motions) and estimated a total enclosed mass of $M_{\text{dyn}} \unsim 2.5\text{--}3.0 \times 10^{11} \text{ M}_\odot$ at $30$~kpc with $M/L$ rising by a factor of $5$--$6$ compared to the central $M/L_B$.

It should be noted that previous spectroscopic studies of NGC~2865 were limited to the central regions, and only along the major and minor axes. \citetalias{Hau1999} relied on the low-resolution Lick/IDS index system (Full width at half-maximum (FWHM) \unsim$8.4\text{--}11.5\,\text{\AA}$, see \citet{Worthey1994}) which lack proper calibration for non-solar \aFe\, abundance ratios \citep{Thomas2003} while \citet{Reda2007} used the single-burst, luminosity-weighted stellar population models of \citet{Thomas2003} which did not properly account for a multi-epoch star-formation history, thus making an accurate reconstruction of the assembly history uncertain. Furthermore, due to the faintness of the stellar shells ($\mu_V \gtrsim 24\text{--}26$~\SBunit), characterising its  properties, and by extension that of the disrupted satellite galaxy, directly from spectroscopy has always been challenging. These have made inferring the nature of the merger type and the disrupted progenitor galaxy ambiguous. High SNR MUSE IFU data is now available for NGC~2865, which affords us the opportunity to employ state-of-the-art full-spectrum fitting, modern stellar population libraries, and dynamical models to explore the evolutionary link between the faint stellar shells and the CKC, fully reconstruct the star formation history (SFH) of the galaxy, and to map out its mass distribution. 

This work is organised thus. Section~\ref{obs_data} describes the imaging and spectroscopic data used in this work. Section~\ref{data_analysis} describes our photometric and spectroscopic analyses in detail. In Section~\ref{results} we present the results of these analyses and perform a dynamical modelling of NGC~2865 using our data and results from Section~\ref{data_analysis}. We discuss the implications of our results in Section~\ref{discuss} and summarise the key findings in Section~\ref{summ}. Throughout this work, we adopt an $H_{0} = 73 \pm 5~\kms \rm{Mpc}^{-1}$ and at the distance of NGC~2865, $1\arcsec$ corresponds to $\unsim183$~pc.

\section{Observations and data}
\label{obs_data}
An archival, science-ready, tiled mosaic MUSE data cube of the field of view (FoV) of NGC~2865 is publicly available as part of the observing program PI: Husemann B.; 106-2155. NGC~2865 was observed for a total of $2600$~s, with the bright galaxy central region observed for $150$~s, while the faint outer parts of the galaxy, including the stellar shell regions, were observed in $7$ tiles each for $350$~s. The mosaic cube covers a $4.07\arcmin$ FoV and reaches a photometric depth of $22.1$ AB mag in the faintest unbinned spaxel. The data was acquired in the Wide Field Mode (WFM) with a spatial resolution of $0.2\arcsec$ per pixel, a spectral range that spans $4750-9350\,\text{\AA}$ in steps of $1.25\,\text{\AA}$. Average seeing during the observation is $0.7\arcsec$. We retrieved the calibrated, sky-subtracted data cube from the ESO Archive Science Portal\footnote{\url{https://archive.eso.org/scienceportal/home}} reduced with the standard reduction pipeline.

Additionally, we retrieved the publicly available $V$-band (F606W filter) \textit{HST}/ACS imaging data of NGC~2865 as part of the observing program PI: Carter; 9399, from the Miluski Archive for Space Telescpes (MAST) Portal\footnote{\url{https://mast.stsci.edu}} of the Space Telescope Science Institute (STScI). The bandpass of this imaging data is spectrally coincident with the MUSE data. We use this photometric data in Section~\ref{dynMod} for the dynamical modelling of NGC~2865, and to characterise the disrupted progenitor. The \textit{HST} data described here may be obtained from the MAST archive via the Digital Object Identifier at \citet{MAST_HST_DATA}.

\begin{figure}
\centering
\includegraphics[width=0.48\textwidth]{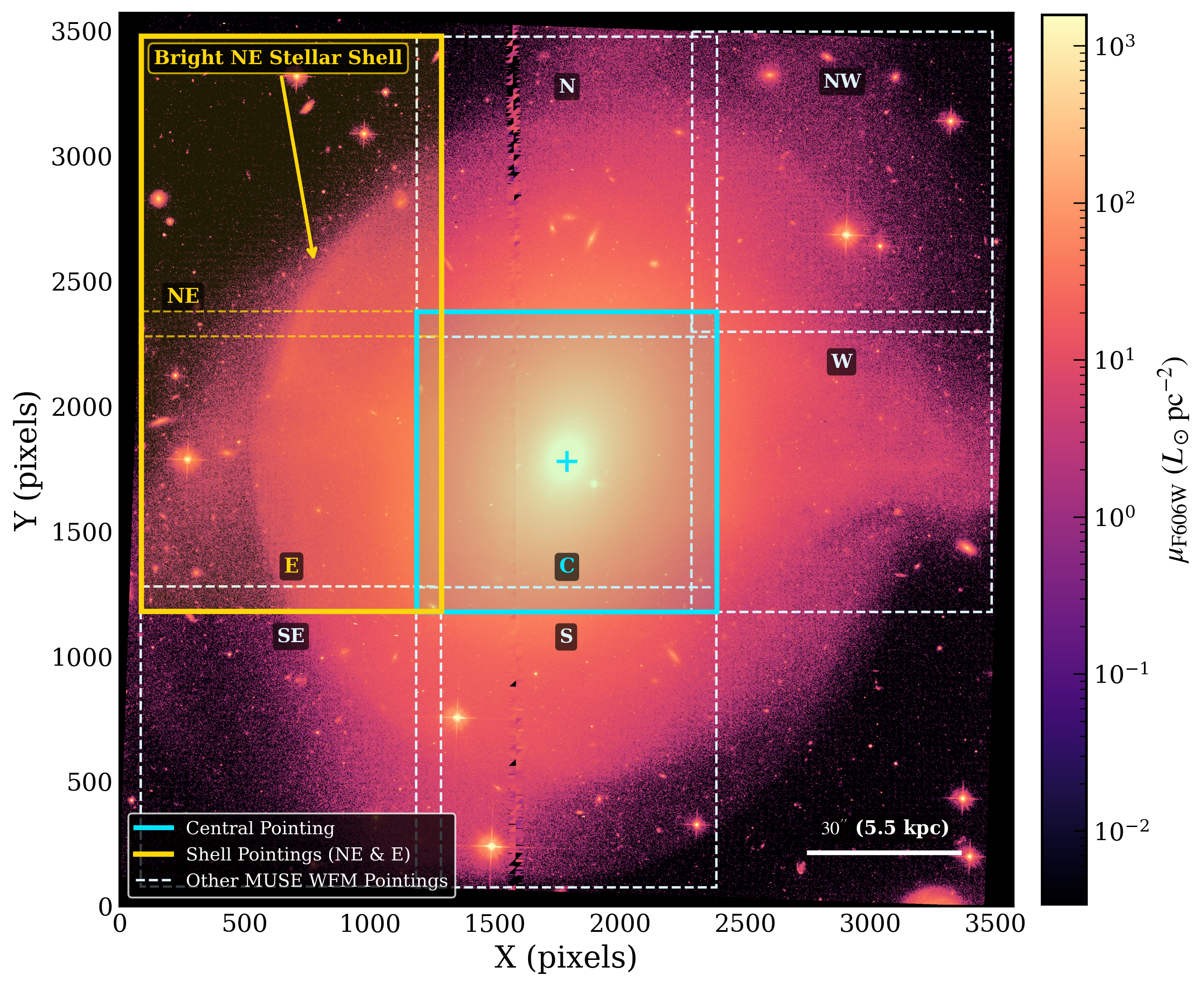}
\caption{Overlay of the VLT/MUSE WFM pointings on the \textit{HST}/ACS F606W image of NGC~2865. North is up and East is left. The central pointing (the cyan border) covers the central kinematic component and the main body of the galaxy. Although the system of stellar shells is visible across the galaxy outskirts in the outer pointings, we are only able to obtain useful shell spectral data in the bright NE stellar shell (the yellow border).}
\label{fig:HST_MUSE}
\end{figure}

We overlay the VLT/MUSE WFM pointings on the \textit{HST}/ACS F606W image in Figure~\ref{fig:HST_MUSE} and note that although the outer mosaic tiles cover several shells across the galaxy outskirts beyond the central pointing, spectral data with useful signal-to-noise for shell spectroscopy is restricted to the bright NE shell within the \texttt{NE} and \texttt{E} fields (yellow border), which we exclusively use for further analysis. This NE stellar shell corresponds to Shell~6 (located just interior to the fainter outer concentric Shell~7) in the $\text{H\,\textsc{i}}$--optical overlay of \citet[][their Fig.~1c]{Schiminovich1995}.

\begin{figure*}
    \centering
    \includegraphics[width=\textwidth]{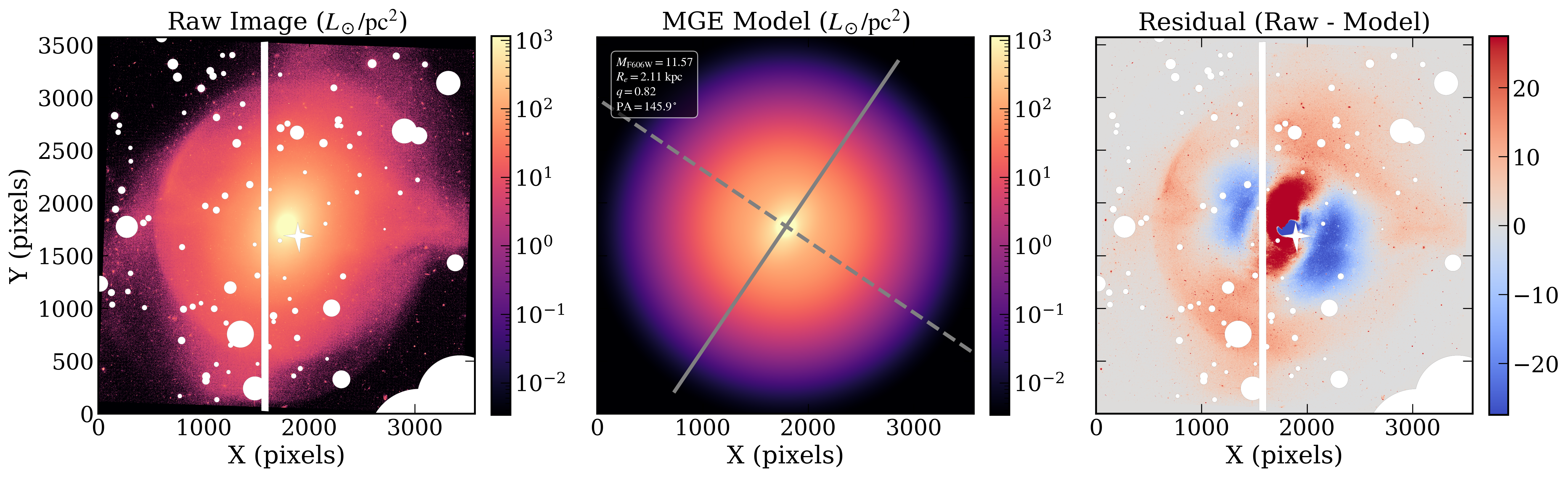}
    \caption{Two-dimensional Multi-Gaussian Expansion (\textsc{mge}) surface brightness modelling of NGC~2865. North is up and East is left in all the subpanels, and each image is $32 \,\text{kpc} \times 32 \, \text{kpc}$.
    \textit{Left panel:} Surface brightness distribution $I_{\mathrm{raw}}$ derived from \textit{HST}/ACS F606W imaging, in units of $L_{\odot}\,\mathrm{pc}^{-2}$. White circular patches show interlopers in the field of view that have been masked from this analysis. Note the cross-shaped mask near the galaxy centre on a bright foreground star. The white vertical stripe masks the detector chip artefact. 
    \textit{Middle panel:} Reconstructed 2D \textsc{mge} surface brightness model $I_{\mathrm{model}}$, convolved with the multi-Gaussian \textit{HST} point-spread function (PSF). Solid and dashed lines show the major and minor photometric axes, respectively. The inset legend shows the derived global parameters: total apparent F606W-band magnitude $M_{\mathrm{F606W}}$, circularised effective radius $R_e$, global axial ratio $q$, and major-axis position angle $\mathrm{PA}$. 
    \textit{Right panel:} Residual surface brightness map ($\Delta I = I_{\mathrm{raw}} - I_{\mathrm{model}}$), in units of $L_{\odot}\,\mathrm{pc}^{-2}$. The residual image features non-Gaussian substructures, including nuclear-scale asymmetries ($\lesssim 5\arcsec$) and extended, low-surface-brightness outer stellar shells ($R \gtrsim 40\arcsec$).}
    \label{fig:MGE_NGC2865}
\end{figure*}

\begin{figure}
    \includegraphics[width=0.48\textwidth]{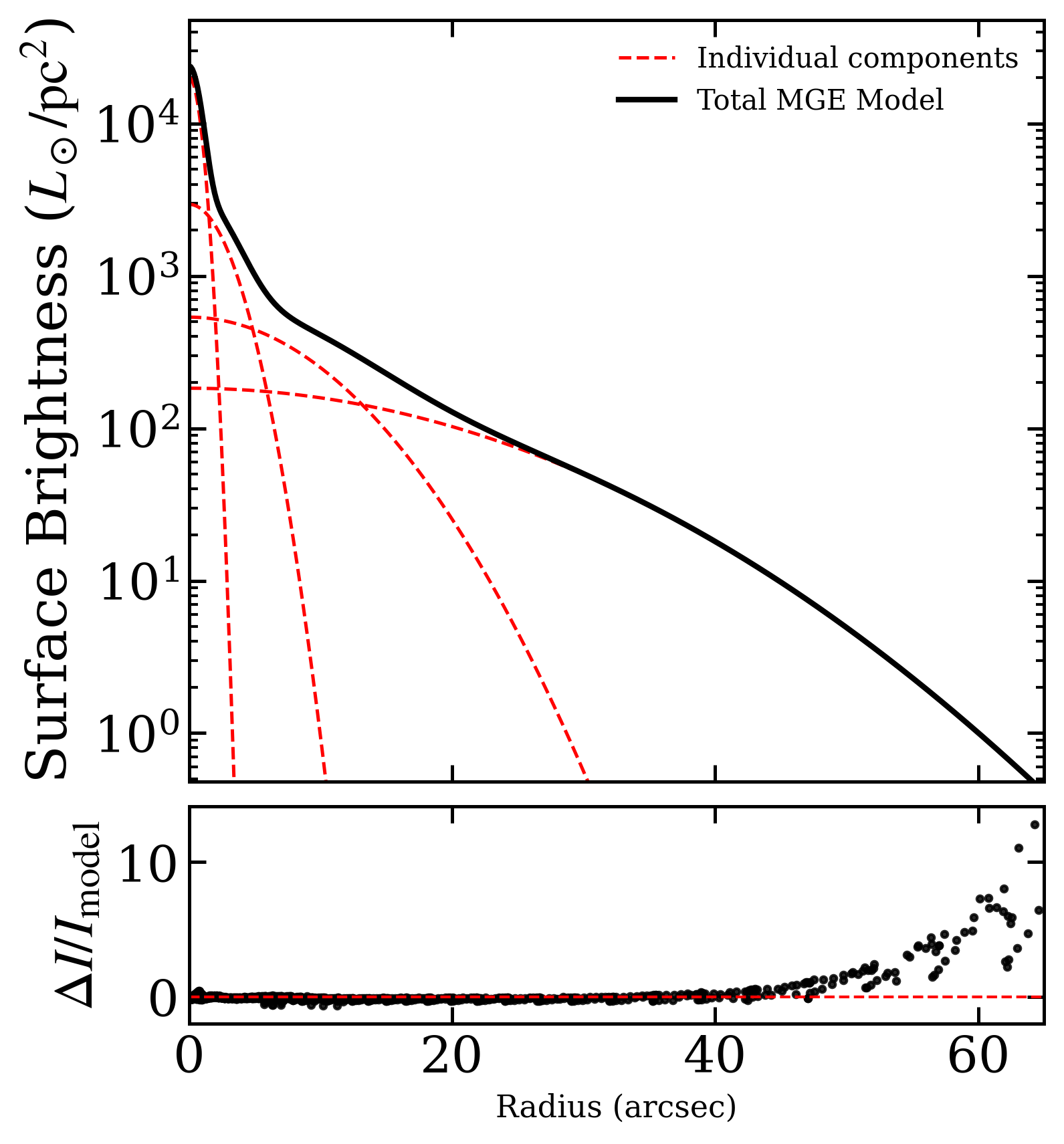}
    \caption{One-dimensional \textsc{mge} surface brightness profile and fractional residuals for NGC~2865. 
    \textit{Top panel:} Radial surface brightness profile in units of $L_{\odot}\,\mathrm{pc}^{-2}$ extracted along the major axis out to $R = 65\arcsec$. The red dashed curves are the individual 1D projections of the PSF-convolved \textsc{mge} Gaussian components, while the solid black line represents the total reconstructed \textsc{mge} host model. 
    \textit{Bottom panel:} Fractional radial surface brightness residuals, defined as $\Delta I / I_{\mathrm{model}} = (I_{\mathrm{raw}} - I_{\mathrm{model}}) / I_{\mathrm{model}}$, with the red horizontal dashed line marking zero residual. The smooth host galaxy profile shows excellent agreement ($\Delta I / I_{\mathrm{model}} \approx 0$) out to $R \approx 50\arcsec$, beyond which a pronounced fractional excess ($\Delta I / I_{\mathrm{model}} \approx 2$--$12$) quantitatively captures the low-surface-brightness stellar shell substructure that dominates the outer envelope.}
    \label{fig:MGE_SB}
\end{figure}

\section{Data Analysis}
\label{data_analysis}
\subsection{\textsc{mge} photometry of NGC~2865}
\label{mge}
We use the Multi-Gaussian Expansion \citep[\textsc{mge};][]{Monnet1992, Emsellem1994} formalism to describe the complex light distribution in NGC~2865 rather than the usual parametric fitting tools (\textsc{galfit} -- \citealt{Peng2002} or \textsc{imfit} -- \citealt{Erwin2015}). This analysis lays the groundwork for the dynamical modelling in Section~\ref{dynMod} and is also used in Section~\ref{prog_mass} to derive an estimate for the mass of the disrupted satellite. \textsc{mge} describes the observed, projected 2D surface brightness distribution of a galaxy as a series of coaxial, concentric 2D Gaussian functions that are superimposed on one another. We use the \texttt{MgeFit}\footnote{\url{https://pypi.org/project/mgefit/}} package \citep{Cappellari2002}, available helper functions (published in the \texttt{JAMPY} package), and custom \texttt{PYTHON} scripts to determine galaxy structural properties such as the effective radius ($R_{\mathrm{e}}$), position angle (PA) and axial ratio (q) \citep{Cappellari2008}. 

We show the raw $V$-band image (in units of $L_\odot/\text{pc}^{2}$), the $2$D constructed \textsc{mge} galaxy model and the residual image in Figure~\ref{fig:MGE_NGC2865}. Foreground objects (stars and globular clusters) and background galaxies are identified and masked out from this analysis. We also show the $1$D surface brightness profile in Figure~\ref{fig:MGE_SB}. The images have been corrected for Galactic extinction in the direction of NGC~2865 using $A_\text{F606W} = 0.21$ from the extinction maps of \citet{Schlafly2011}. The solar absolute magnitude of $M_{\odot, \text{F606W}} = 4.74\text{ mag}$ from \citet{Willmer2018} was used in converting the flux counts from the image to surface luminosity density. 

We measure a total apparent F606W magnitude (AB) of $m_\text{F606W} = 11.57$ and a circularised effective radius, following \citet{Cappellari2013}, of $R_e = 2.11\, \text{kpc}$. For comparison, the corresponding total apparent magnitude from NED\footnote{NASA/IPAC Extragalactic Database -- \url{https://ned.ipac.caltech.edu/}} is $11.34$. The surface luminosity density decreases from \unsim$1.2 \times 10^3 \, L_\odot/\text{pc}^2$  (corresponding to an AB surface brightness of \unsim$18.8 \, \text{mag/arcsec}^2$) within the inner $5$\arcsec\, region to \unsim$5.0 \, L_\odot/\text{pc}^2$ (\unsim$24.8 \, \text{mag/arcsec}^2$) in the outskirt region (\unsim$50$\arcsec) where the galaxy light is dominated by the stellar shells. 
 
\subsection{Spectral extraction from the MUSE datacube}
Due to a general preponderance of low SNR spaxels in the outer tiles of the mosaicked datacube and discontinuities due to brightness fall-off along the overlapping edges of the separate tiles, we restrict the construction of Voronoi bins to the central MUSE pointing, excluding all individual spaxels where the continuum $\text{SNR}\, <\, 3$. We used the \texttt{VORBIN} package by \citet{Cappellari2003} to achieve a SNR of $60$ per bin, appropriate for extracting kinematics and stellar population parameters from full-spectrum fitting. Additionally, we extracted three co-added 1D spectra, in light-bucket mode, from the galaxy centre region (corresponding to the CKC), an outer annulus region, and the relatively bright stellar shell in the NE direction from the galaxy centre (see Section~\ref{aper} for more details), respectively. The extracted spectrum from the stellar shell region, where we estimate an average surface brightness of \unsim$24 \, \text{mag/arcsec}^2$,  has a continuum $\text{SNR}$ of \unsim15.

\subsection{Spectral fitting of the MUSE data}
\label{spectral_fitting}
We perform full-spectrum fitting using the Penalized Pixel-Fitting (p\textsc{pxf}) code \citep{Cappellari2004, Cappellari2017} to extract the stellar kinematics and stellar population properties from the Voronoi-binned MUSE datacube and the aperture extracted spectra. We restrict the fitting range to the rest-frame spectral interval of $4800 \le \lambda \le 6600~\text{\AA}$. This wavelength window covers critical diagnostic absorption features--including $\text{H}\beta$, $\text{Fe5015}$, $\text{Mg}_b$, $\text{Fe5270}$ and $\text{Fe5335}$--while capturing key nebular emission lines ($\text{H}\beta$, [\text{O\,III}]$\lambda\lambda4959, 5007$, [\text{N\,II}]$\lambda\lambda6548, 6583$, and $\text{H}\alpha$). Gas emission features are modelled simultaneously as independent Gaussian components to prevent template mismatch and emission contamination of the underlying stellar absorption line profiles. We constrained the Balmer emission line ratios via Case~B recombination physics to break the absorption-emission line degeneracy

To model the stellar populations and star formation histories in NGC~2865, we adopt the empirical \textsc{emiles} spectral library \citep{Vazdekis2016} as our primary template set. The \textsc{emiles} templates cover a grid spanning $63\text{ Myr} \le t \le 15.8\text{ Gyr}$ in age and $-1.71 \le [\mathrm{Z/H}] \le +0.22$ in total metallicity, offering high empirical spectral fidelity at an 
instrumental resolution matching our MUSE data ($\mathrm{FWHM} \approx 2.51\text{ \AA}$). Furthermore, to model potential deviations from solar abundance ratios, specifically $[\alpha/\mathrm{Fe}]$, we complement our analysis with the semi-empirical s\textsc{miles} stellar population library \citep{Knowles2021, Knowles2023}. Because s\textsc{miles} is built upon the same empirical MILES star library \citep{SanchezBlazquez2006, FalconBarroso2011}, it ensures internal consistency with our \textsc{emiles} fits. s\textsc{miles} applies differential theoretical corrections derived from ATLAS9 model atmospheres \citep{Kurucz1993} to construct templates spanning $-0.20 \le [\alpha/\mathrm{Fe}] \le +0.60\text{ dex}$ across a wide range of ages and metallicities at fixed spectral resolution ($\mathrm{FWHM} = 2.5\text{ \AA}$).

Additionally, to test for potential recent starburst activity ($t < 60\text{ Myr}$), we conducted parallel fits using the Flexible Stellar Population Synthesis (\textsc{fsps}) models \citep{Conroy2009, Conroy2010}, taking advantage of their coverage down to $1\text{ Myr}$ ($1\text{ Myr} \le t \le 13.5\text{ Gyr}$; $-2.0 \le [\mathrm{Z/H}] \le +0.2$). While \textsc{fsps} provides a sensitive diagnostic for tracing young populations, incorporating unconstrained ultra-young continuum components ($1\text{--}6\text{ Myr}$) yielded light fractions unbacked by the expected $\mathrm{H}\alpha$ recombination line emission (see Figure~\ref{fig:ngc2865_kin}, subpanel g), indicating continuum-extinction degeneracies rather than genuine ongoing star formation. We therefore adopt the \textsc{miles}-family templates (\textsc{emiles} and s\textsc{miles}) for all primary scientific determinations, while using the \textsc{fsps} comparisons to confirm our general fits.

All template spectra used in our MUSE full-spectrum fitting were convolved to the wavelength-dependent spectral resolution of MUSE obtained from the relation in \citet{Bacon2017}. We determined the best-fit spectrum by modelling the observed spectrum as a non-negative, linear combination of optimal Single Stellar Population (SSP) templates, regularised according to the $\Delta \chi^2 = \sqrt{2N}$ smoothness criterion from \citet{Cappellari2023}, where $N$ is the number of good spectral pixels.

In the case of the 1D spectra, we estimated $1\sigma$ uncertainties on all kinematic and stellar population parameters through Monte Carlo realisations. Uncertainties on the kinematic parameters were derived by fitting multiple spectra generated by perturbing the best-fit spectra with Poisson noise scaled such that the target continuum shape is maintained, whereas the uncertainties on the stellar population parameters were determined via the residual bootstrapping algorithm applied to the best-fit spectra as recommended in \citet{Cappellari2023}. We also used the optimal stellar templates (after filtering out the nebular emission templates) to reconstruct the star formation history and cumulative stellar mass assembly of the galaxy. To do this, we converted the light-weights of the optimal templates into stellar mass-weights using the intrinsic flux normalisation of each template spectrum. Summing the mass-weights across all metallicities for each age bin and dividing by its duration, i.e., the age bin width, gives the time-resolved star formation rate and the cumulative stellar mass assembly.

\section{Results}
\label{results}
\subsection{Stellar and ionised gas kinematics in NGC~2865}
\label{kinematics}
\begin{figure*} 
  \centering
  \includegraphics[width=0.9\linewidth]{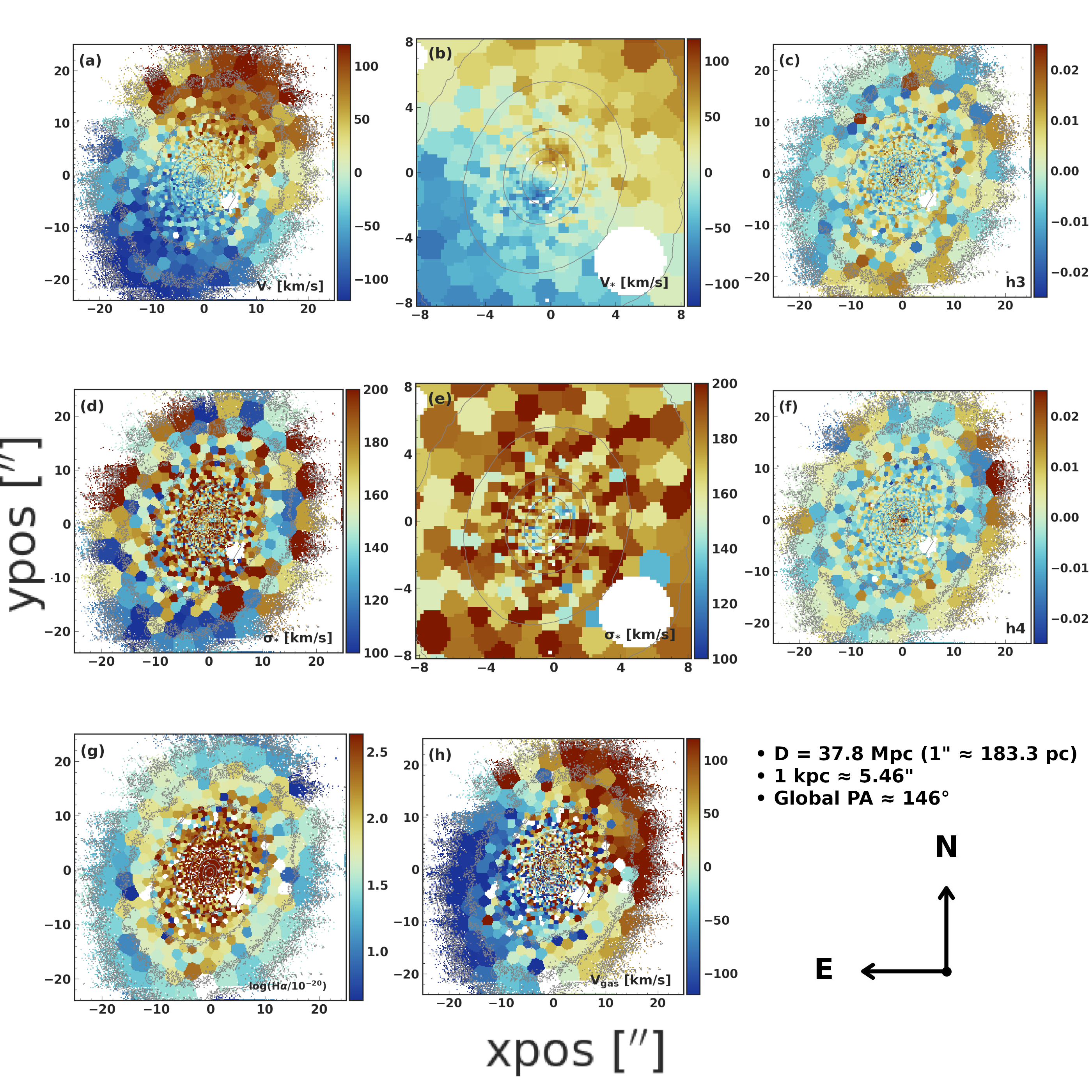}
  \caption{Stellar and ionised gas $2\text{D}$ kinematic maps of NGC~2865. At the distance of $37.8\, \text{Mpc}$, $1$~kpc corresponds to \unsim$5.5\arcsec$ in the plots. North is up, East is Left in all the subpanels. Overlaid grey contours represent surface brightness isophotes. Masked regions correspond to foreground stars, failed or excluded Voronoi bins.
  \textbf{Top and Middle Row:} Line-of-sight (LOS) stellar kinematics showing (a) rotation $V_{\rm los} - V_{\rm sys}$ and the embedded co-rotating central kinematic component (CKC), 
  (b) a high-resolution zoom of the inner $8\arcsec \times 8\arcsec$ region highlighting the co-rotating CKC, 
  (c) Higher-order Gauss-Hermite $h_3$ skewness parameter of the stellar LOS velocity distribution, showing systematic anti-correlation with $V_{\rm los}$, 
  (d) Stellar velocity dispersion $\sigma_*$ featuring a prominent nuclear $\sigma$-drop ($\sigma_* \approx 160\text{ km s}^{-1}$) embedded in a high velocity dispersion spheroid, 
  (e) same as in (b) but for the stellar velocity dispersion, highlighting the central $\sigma_*$ dip, 
  (f) Gauss-Hermite $h_4$ kurtosis parameter peaking in the central nucleus ($h_4 \ge +0.02$),  
  \textbf{Bottom Row:} (g) Warm ionised gas distribution, shown as the integrated $\log({\rm H}\alpha)$ line emission, highlighting the central nuclear peak and (h) ionised gas velocity field, showing a general alignment with the stellar host. The central $r < 3\arcsec$ decoupled region is dynamically cold and gas-rich.}
  \label{fig:ngc2865_kin}
\end{figure*}

We show the stellar and ionised gas kinematics of NGC~2865 in Figure~\ref{fig:ngc2865_kin}, noting that at a distance of $D = 37.8\text{ Mpc}$, $1\text{ kpc} \unsim 5.46\arcsec$. p\textsc{pxf} full-spectrum fitting of the Voronoi-binned MUSE datacube provides a 2D mapping of the stellar line-of-sight (LOS) velocity distribution parametrised by its moments ($V_*$, $\sigma_*$, $h_3$, $h_4$) as well as the distribution and kinematics of the ionised gas ($V_{gas}$) across the FoV of NGC~2865. All LOS stellar and ionised-gas velocities presented in Figure~\ref{fig:ngc2865_kin} are measured relative to the adopted global systemic recession velocity of NGC~2865, $V_{\mathrm{sys}} = 2627\text{ km s}^{-1}$ ($z_{\mathrm{sys}} = 0.008763$). Across the Voronoi-binned central pointing, the stellar velocity residuals $V_{\mathrm{los}} - V_{\mathrm{sys}}$ have a median of $-14.23\text{ km s}^{-1}$ and a standard deviation of $85.92\text{ km s}^{-1}$ (reflecting the large-scale rotational velocity gradient across the field).

Large-scale regular, symmetric rotation is visible across the main galaxy stellar body extending out to $r \unsim 25\arcsec$ (\unsim $4.5\text{ kpc}$), with the rotation amplitude rising to $\unsim120\text{ km s}^{-1}$. The kinematic PA is clearly defined at \unsim$146\degr$, in alignment with the photometric PA. The regular rotation pattern agrees with previous 1D long-slit analysis (\citetalias{Hau1999}; \citealp{Reda2007}). The kinematic PA also agrees with the orientation of extended tidal $\text{H\textsc{i}}$ ring detected at multi-kiloparsec scales by \citet{Schiminovich1995}. The zoomed-in view of the galaxy central $r \lesssim 3\arcsec$ ($\unsim 0.5\text{ kpc}$) region in Figure~\ref{fig:ngc2865_kin}\,b shows a fast-rotating nuclear disc with a steep rise in the rotation amplitude up to $\unsim \pm 60\text{--}70\text{ km s}^{-1}$ within $r \lesssim 1.5\arcsec$ before falling to $\unsim \pm 20\text{--}30\text{ km s}^{-1}$, along the kinematic PA axis. This is the co-rotating CKC.

The stellar velocity dispersion maps (Figure~\ref{fig:ngc2865_kin}\,d \& e) show two striking dynamical features -- first, a localised central depression within $r \lesssim 2\arcsec$ associated with the fast-rotating CKC; and second, a surrounding, extended plateau of elevated dispersion ($\sigma_* \sim 180\text{--}200\,\mathrm{km\,s^{-1}}$) spanning $2\arcsec \lesssim r \lesssim 10\arcsec$, beyond which $\sigma_*$ declines at larger radii. Closer inspection of the inner $r \lesssim 2\arcsec$ region (Figure~\ref{fig:ngc2865_kin}\,e) shows that the central $\sigma_*$ drop has two lobes, consisting of two localised pockets of low dispersion ($\sigma_* \sim 130\text{--}145\,\mathrm{km\,s^{-1}}$). Such double-peaked $\sigma_*$ depressions are characteristic of a dynamically cold nuclear stellar disc or ring embedded within a hotter bulge \citep[e.g.,][]{Emsellem2001, Wozniak2003, MendezAbreu2014}.

Figure~\ref{fig:ngc2865_kin}\,c \& f show the Gauss-Hermite higher-order moments $h_3$ and $h_4$ which parametrise non-Gaussianities in the stellar LOS velocity distribution \citep{vdMarel1993, Gerhard1993}. We note the qualitative anti-correlation between $V_*$ and $h_3$ across the CKC - a characteristic signature of an inclined, fast-rotating stellar disc embedded within a dispersion-supported spheroidal host \citep{Bender1994, Bendo2000}. Furthermore, the sharp central $h_4$ peak ($h_4 \unsim +0.03 \pm 0.01 $) is indicative of a narrow-winged LOS velocity distribution produced by LOS velocity superposition of the low-dispersion nuclear disc and the high-dispersion host spheroid \citep{Gerhard1993, Naab1999, Naab2001}. Naab \textit{et al.} already remarked in their simulations that an intermediate or minor, gas-rich merging event is required to produce these $h_3$ and $h_4$ features.

Figure~\ref{fig:ngc2865_kin}\,g \& h show the $\text{H}\alpha$ distribution and the ionised gas kinematics in NGC~2865. $\text{H}\alpha$ emission is concentrated within the central $12\arcsec$ radius, with a steep profile that peaks strongly in the nucleus ($\log(\text{H}\alpha) \unsim 2\text{--}2.5$). This central emission peak is spatially coincident with the CKC and the nuclear stellar $\sigma$-drop, providing direct physical evidence linking the gas reservoir to the peculiar kinematics. The large-scale ionised gas disc rotates in the same sense as the stars. We note that, unlike dedicated ionised-gas studies that typically extract emission-line kinematics on a spaxel-by-spaxel basis, the Voronoi tessellation used here was optimised for the stellar continuum. This produces small bins in the bright inner $r \lesssim 10''$ (where lower emission-line amplitude-over-noise against the bright continuum and localised clumpy gas motions introduce bin-to-bin scatter) and larger bins at $r \gtrsim 10''\text{--}25''$, where the global velocity gradient is cleanly resolved. Nevertheless, our MUSE $\text{H}\alpha$ velocity map complements the more extended VLA observations of \citet{Schiminovich1995}, who revealed a central $\text{H\,\textsc{i}}$ deficit surrounded by a broken outer $\text{H\,\textsc{i}}$ ring at $r \approx 1.5'\text{--}4'$. Across these outer MUSE bins, the $\text{H}\alpha$ gas rotates in the same sense as both the stars and the outer $\text{H\,\textsc{i}}$ ring, blueshifted toward the E/SE and redshifted toward the W/NW ($\text{PA}_{\text{gas}} \approx 105^\circ\text{--}130^\circ$, or $285^\circ\text{--}310^\circ$ on the receding side). This closely matches the kinematic orientation of the outer $\text{H\,\textsc{i}}$ velocity field ($\text{PA}_{\text{HI}} = 130^\circ \pm 5^\circ$, reported as $310^\circ \pm 5^\circ$ on the receding side by \citealt{Schiminovich1995}) and preserves the same modest ($\sim 15^\circ\text{--}20^\circ$) clockwise offset relative to the stellar kinematic major axis ($\text{PA}_{\text{global}} \approx 146^\circ$), pointing to a shared merger origin across the multi-phase gas and stellar components.

\begin{figure*}
  \centering
  \includegraphics[width=\textwidth]{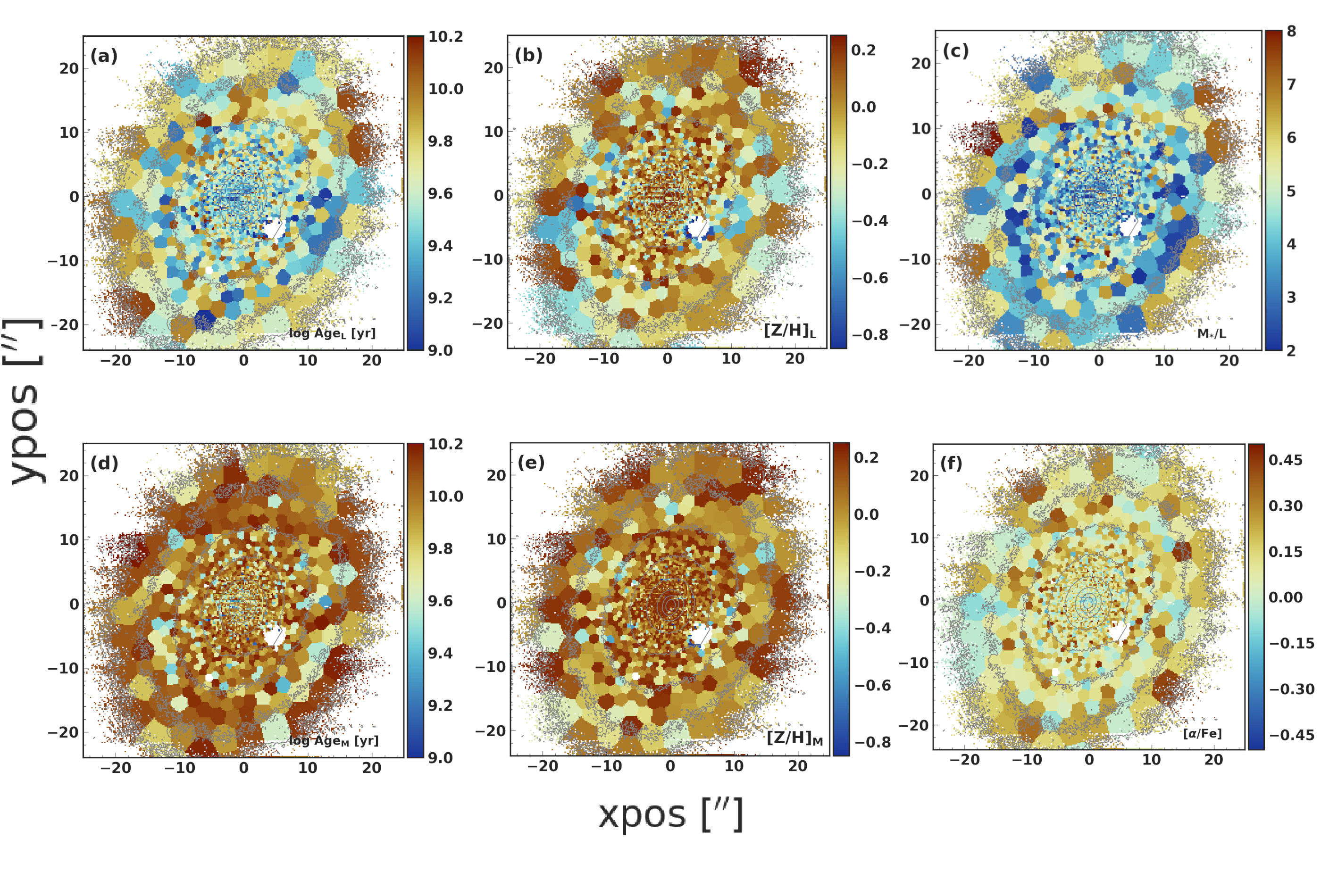}
  \caption{Spatially resolved 2D stellar population maps of NGC~2865 derived from p\texttt{pxf} full-spectrum fitting with the \textsc{emiles} library (subpanels a--e) and the s\textsc{miles} library (subpanel f). Orientation, scale, masked regions and overlaid contours are the same as in Figure~\ref{fig:ngc2865_kin}. 
  \textbf{(a)} Light-weighted stellar age ($\log\mathrm{Age}_{\mathrm{L}}$ [yr]), showing a young central nucleus ($r \lesssim 5\arcsec$, $\unsim 1\text{--}2\text{ Gyr}$). 
  \textbf{(b)} Light-weighted stellar metallicity ($[\mathrm{Z/H}]_{\mathrm{L}}$), showing super-solar metallicity in the inner core and a negative radial gradient. 
  \textbf{(c)} Stellar mass-to-light ratio ($M_*/L$), with a prominent central depression ($M_*/L \unsim 2.0\text{--}3.5$). 
  \textbf{(d)} Mass-weighted stellar age ($\log\mathrm{Age}_{\mathrm{M}}$ [yr]), highlighting a uniformly old population ($\log\mathrm{Age}_{\mathrm{M}} \unsim 9.8\text{--}10.1$) across the entire galaxy. 
  \textbf{(e)} Mass-weighted stellar metallicity ($[\mathrm{Z/H}]_{\mathrm{M}}$), showing an extended enriched central structure. 
  \textbf{(f)} Abundance ratio \aFe\, revealing a near-solar central core (\aFe $\unsim 0$) embedded within an $\alpha$-enhanced host spheroid (\aFe $\unsim +0.2$). 
}
  \label{fig:spp_maps}
\end{figure*} 
 
\subsection{Stellar population properties of NGC~2865}
\label{pop}
We show $2\text{D}$ maps of the stellar population parameters (age, metallicity, mass-to-light ratio, and \aFe\ ratio) obtained from full-spectrum fitting with p\textsc{pxf} using the \textsc{emiles} and s\textsc{miles} spectral libraries in Figure~\ref{fig:spp_maps}. The light-weighted (LW) and mass-weighted (MW) age maps in subpanels a \& d of Figure~\ref{fig:spp_maps}~show remarkably different age distributions. While the MW age map shows a uniformly old age distribution of $\log \text{Age} \unsim 9.8 - 10.1$ ($>6.0 - 12.5 \text{ Gyr}$) across the entire galaxy body, including the CKC region, the LW age map shows significant structure. The CKC region has LW ages that range between $\log \text{Age} \unsim 9.0$ and $9.3$ ($\unsim 1.0\text{--}2.0 \text{ Gyr}$), only rising to old, quiescent values of $\log \text{Age} \unsim 9.8 - 10.1$ ($\unsim 6.3 - 12.5 \text{ Gyr}$) in the galaxy outskirts. This Age dichotomy evidently shows that the young stars formed during the merger dominate the optical spectrum but contribute only a small fraction of the total stellar mass in the CKC region.

Figure~\ref{fig:spp_maps}\,b \& e shows that stars in the CKC region are enriched to super-solar metallicities, be it from the LW or the MW metallicity maps. Stellar metallicity varies from $[\mathrm{Z/H}] \unsim +0.2$~dex in the CKC region to $[\mathrm{Z/H}] \unsim -0.2$~dex in the galaxy outskirts displaying a steep, negative radial gradient. This suggests either a pre-enrichment and/or self-enrichment (after the accompanying starburst event) of the gas that was funnelled into the galaxy centre during the merger event.

\begin{figure}
    \includegraphics[width=0.48\textwidth]{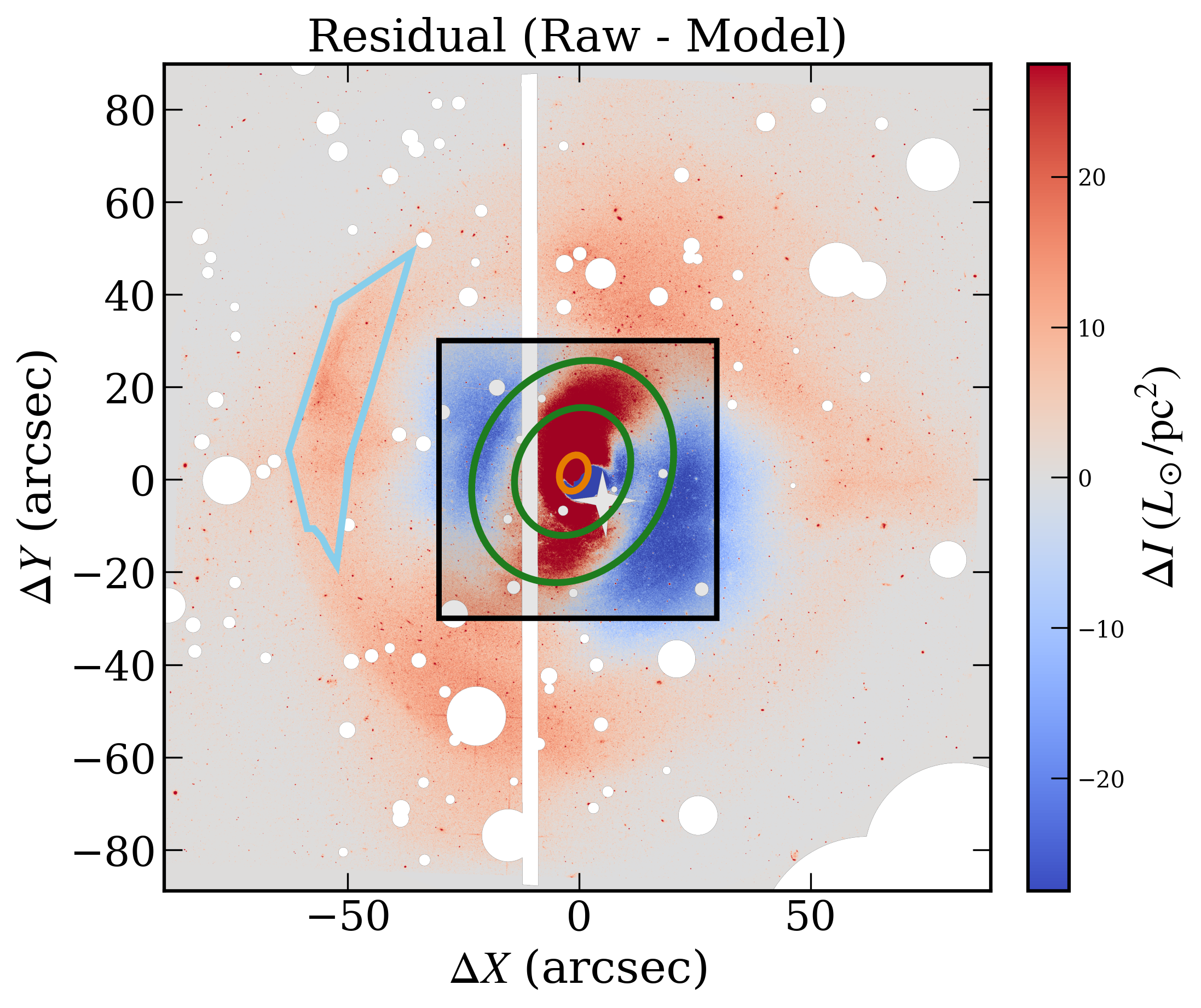}
    \caption{Aperture regions used for extracting $1\text{D}$ spectra from the CKC region (orange ellipse), the surrounding host galaxy stellar body (green annulus) and the bright NE stellar shell (skyblue polygon) overlaid on the residual \textit{HST}/ACS F606W surface brightness map. The shell aperture is at a projected galactocentric distance of $\unsim 10\text{ kpc}$. We also show footprint of the central MUSE pointing (in black) to guide the eye.}
    \label{fig:aper}
\end{figure}

\begin{figure}
\centering
\includegraphics[width=0.48\textwidth]{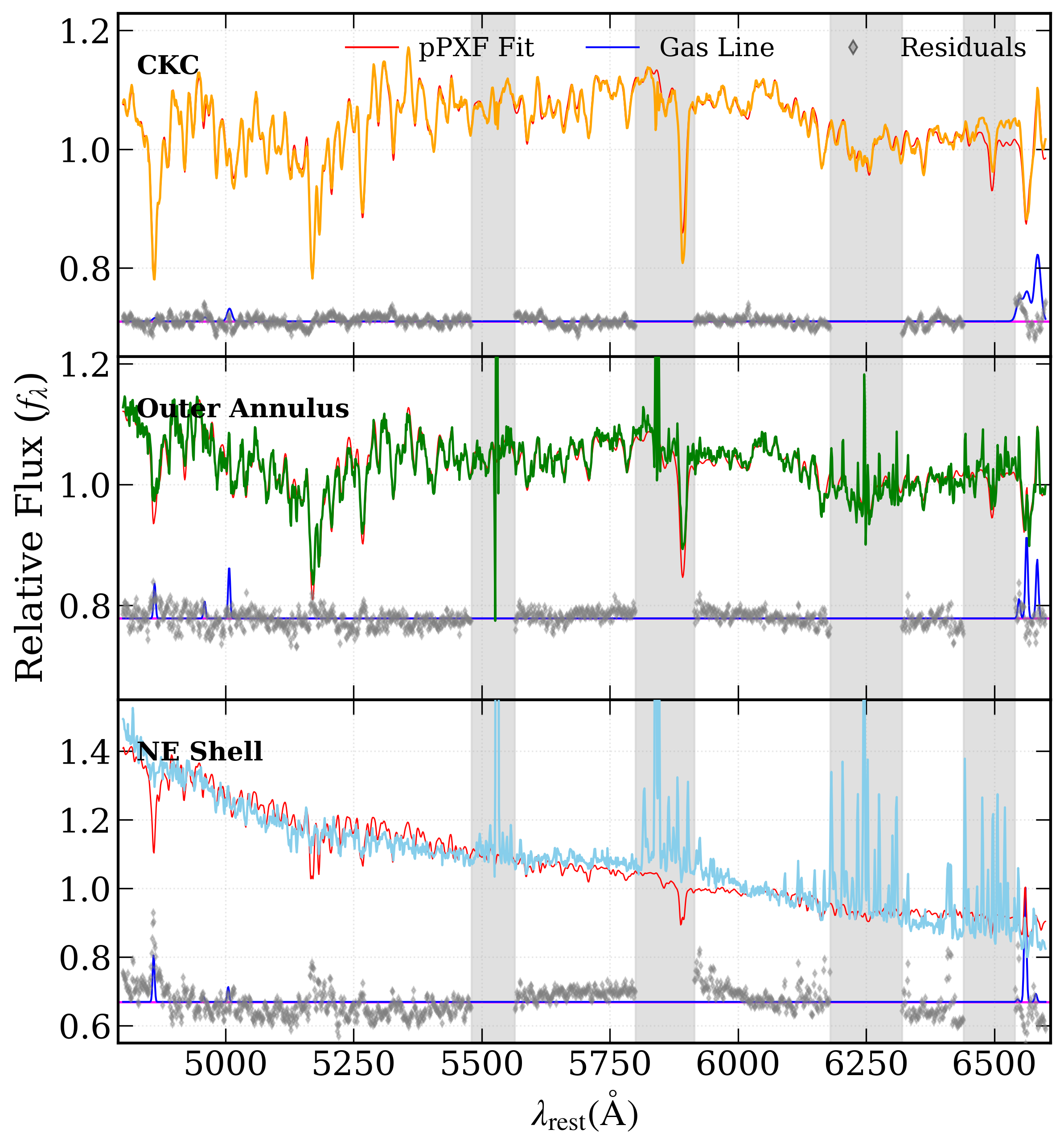}
\caption{Full-spectrum p\textsc{pxf} fits to rest-frame, integrated 1D spectra ($\lambda_{\mathrm{rest}} \approx 4800\text{--}6600\,\text{\AA}$) extracted from the three regions of NGC~2865, colour-coded according to the spatial apertures defined in Figure~\ref{fig:aper}. \textbf{Top panel:} Central kinematic component (CKC); $r < 0.3\,R_{\mathrm{e}}$), extracted from the central orange aperture. \textbf{Middle panel:} Main galaxy body (Outer Annulus; $1\text{--}2\,R_{\mathrm{e}}$), extracted from the green elliptical annulus. \textbf{Bottom panel:} Faint Northeast (NE) Shell ($R \approx 4.8\,R_{\mathrm{e}}$), extracted from the skyblue aperture overlaying the outer tidal feature. In each subpanel, the observed spectrum is plotted in its corresponding region colour , overplotted with the best-fit p\textsc{pxf} stellar population model in red. Fitted nebular gas emission lines are highlighted in blue and the grey diamonds display the fit residuals. The vertical grey shaded bands indicate regions masked due to telluric contamination and strong night-sky line residuals.}
\label{fig:spectra_fits}
\end{figure}

As expected, the stellar M/L map (Figure~\ref{fig:spp_maps}\,c) closely mirrors the LW Age map \citep[e.g.,][]{Bell2001,Tortora2011,McDermid2015}. This is because the bright, intermediate-mass main-sequence turnoff stars formed in young starbursts overwhelmingly dominate the optical flux,  simultaneously lowering both the local ${M_*/L}$ and the LW age. In the CKC region, ${M_*/L}$ dips below $\unsim 3.0 \, M_\odot/L_\odot$, but rises to $\unsim 5 \, M_\odot/L_\odot$ beyond the CKC region, showing the old, high M/L stellar population of the host spheroid. We use the median ${M_*/L}$ and the total luminosity from Section~\ref{mge} to estimate a total stellar mass of $\log(M_*/M_\odot) = 11.01$.

We show the \aFe~ map in Figure~\ref{fig:spp_maps}\,f, derived using the s\textsc{miles} stellar population library. As with other stellar population parameters, we find a distinct chemical differentiation between the CKC and the outer bulk of the galaxy. The CKC region exhibits lower, near-solar $\alpha$-enrichment while the outer spheroid has \aFe\, values of $ +0.25 \text{ to } +0.40 \text{ dex}$, typical for massive early-type galaxies whose bulk formed via rapid, early starbursts at high redshift ($z \gtrsim 2$) before the onset of significant Type Ia Supernovae (SNe~Ia) iron enrichment \citep{Mehlert2003,Thomas2005,Spolaor2010}. The suppressed \aFe\, ratio in the CKC region suggests that the central starburst was either an extended star formation event or was accompanied by a secondary starburst that lasted long enough for SNe~Ia to yield significant Fe enrichment relative to $\alpha$-elements. We explore this in more detail below where we use integrated 1D spectra extracted from three apertures centred on the CKC, an outer body annulus, and the bright NE stellar shell
shown in Figure~\ref{fig:aper}.

\subsection{Multi-aperture view of the kinematics and stellar population properties of NGC~2865}
\label{aper}
We present the kinematic and stellar population properties obtained from the full-spectrum fitting of the aperture-extracted $1\text{D}$ spectra in Table~\ref{tab:aper_prop}. These apertures 
are from the CKC ($r < 0.3\,R_{\mathrm{e}}$), an outer, main galaxy envelope ($1\,R_{\mathrm{e}} < r < 2\,R_{\mathrm{e}}$), and the prominent NE stellar shell ($R \unsim 4.8\,R_{\mathrm{e}}$) regions, respectively. Again, we remind the reader that due to the low surface brightness in the stellar shells, we are only able to extract spectra with useful SNR from this NE shell. We show the spectra and the corresponding p\textsc{pxf} fits in Figure~\ref{fig:spectra_fits}. The uncertainties on the fit parameters were obtained via the Monte Carlo simulations described in Section~\ref{spectral_fitting}. Additionally, we verified the robustness of our results for these 1D spectra using line-index analysis. This is very important especially in the case of the low SNR spectrum from the NE stellar shell which significantly suffers from telluric OH emission redwards of $5500\text{ \AA}$. In this low SNR regime, the stellar continuum suffers from a degeneracy with the multiplicative polynomial adopted in the p\textsc{pxf} fitting, which may bias the inferred population constraints. We therefore also measured the emission-corrected Lick indices ($\text{H}\beta$ and $[\text{MgFe}]'$) across all the three aperture-extracted spectra, and obtained the important confirmation which securely places the NE shell ($\text{H}\beta = 1.20 \pm 0.20\text{ \AA}$, $[\text{MgFe}]' = 1.14 \pm 0.18\text{ \AA}$) in the old, metal-poor corner of the SSP diagnostic grid, in contrast to the young, metal-rich CKC ($\text{H}\beta = 2.35 \pm 0.04\text{ \AA}$, $[\text{MgFe}]' = 3.18 \pm 0.05\text{ \AA}$), and intermediate-aged outer annulus ($\text{H}\beta = 1.90 \pm 0.10\text{ \AA}$, $[\text{MgFe}]' = 2.15 \pm 0.06\text{ \AA}$) (see Appendix~\ref{app:lick_indices} and Figs.~\ref{fig:lick_spectra}--\ref{fig:lick_grid}).

\begin{table*}
\centering
\caption{Summary of p\textsc{pxf} integrated aperture kinematics \& stellar population properties. $R_{\mathrm{e}} = 11.5\arcsec$ and stellar velocities are measured relative to the adopted global systemic velocity $V_{\mathrm{sys}} = 2627\text{ km s}^{-1}$ ($z_{\mathrm{sys}} = 0.008763$) as $V_{\mathrm{los}} - V_{\mathrm{sys}}$.}
\label{tab:aper_prop}
\begin{tabular}{lccc}
\hline\hline
\textbf{Parameter} & \textbf{CKC ($r < 0.3\,R_{\mathrm{e}}$)} & \textbf{Outer Annulus ($1\text{--}2\,R_{\mathrm{e}}$)} & \textbf{NE Shell ($R \unsim 4.8\,R_{\mathrm{e}}$)} \\
\hline
$SNR$ & 129 & 90 & 15 \\
Redshift ($z$) & 0.008710 & 0.008723 & 0.008464 \\
Stellar velocity $v$ ($\text{km s}^{-1}$) & $-15.87 \pm 1.87$ & $-11.94 \pm 3.54$ & $-89.01 \pm 13.05$ \\
Velocity dispersion $\sigma$ ($\text{km s}^{-1}$) & $159.9 \pm 2.43$ & $168.1 \pm 4.26$ & $77.7 \pm 20.82$ \\
Gauss-Hermite $h_3$ & $-0.0163 \pm 0.0087$ & $0.0045 \pm 0.0136$ & $-0.0124 \pm 0.0059$ \\
Gauss-Hermite $h_4$ & $0.0319 \pm 0.0099$ & $0.0237 \pm 0.0143$ & $-0.0046 \pm 0.0043$ \\
\hline
Light-Weighted Age ($\text{Gyr}$) & $9.43 \pm 0.02$ & $10.10 \pm 0.05$ & $9.99 \pm 0.15$ \\
Mass-Weighted Age ($\text{Gyr}$) & $9.75 \pm 0.04$ & $10.12 \pm 0.02$ & $10.07 \pm 0.04$ \\
Light-Weighted $[\mathrm{Z/H}]$ ($\text{dex}$) & $+0.15 \pm 0.02$ & $-0.71 \pm 0.03$ & $-1.38 \pm 0.06$ \\
Mass-Weighted $[\mathrm{Z/H}]$ ($\text{dex}$) & $+0.17 \pm 0.01$ & $-0.37 \pm 0.04$ & $-1.32 \pm 0.07$ \\
Mass-to-Light Ratio ($M_*/L_V$) & 3.20 & 5.53 & 3.14 \\
\hline
\aFe~($\text{dex}$)  & $0.03 \pm 0.15$ & $ 0.19 \pm 0.15$ & $0.01 \pm 0.15$ \\
\hline\hline
\end{tabular}
\end{table*}

The three aperture regions represent three distinct physical regimes within the galaxy:
\begin{enumerate}
    \item \textbf{Enriched CKC region:} Characterized by a high velocity dispersion ($\sigma \unsim 160\text{ km s}^{-1}$), super-solar metallicity ($[\mathrm{Z/H}] \unsim +0.15\text{ to }+0.17\text{ dex}$), and a solar $\alpha$-element ratio ($\aFe = 0.03 \pm 0.15\text{ dex}$). The LW age ($9.43\text{ Gyr}$) is slightly younger than the MW age ($9.75\text{ Gyr}$), driven by a low $M_*/L_V = 3.20$ that reflects localised post-starburst activity. The near-zero \aFe\, value indicates that central star formation was sustained long enough for SNe~Ia to enrich the dissipatively funnelled gas reservoir with iron, driving \aFe\, back toward solar values.
    \item \textbf{Low metallicity outer annulus:} Maintains an elevated velocity dispersion ($\sigma \unsim 168\text{ km s}^{-1}$) but exhibits an older, uniformly evolved age ($\unsim 10.1\text{ Gyr}$), a high mass-to-light ratio ($M_*/L_V = 5.53$), and mild $\alpha$-element enhancement ($[\alpha/\mathrm{Fe}] = 0.19 \pm 0.15\text{ dex}$). This elevated \aFe\, points to rapid, early star formation truncated on short timescales in the primary early-type host halo before significant Type~Ia SNe enrichment. Furthermore, the offset between LW and MW ($[\mathrm{Z/H}] = -0.71\text{ dex}$ and $[\mathrm{Z/H}] = -0.37\text{ dex}$, respectively) metallicities confirms LOS mixing between a metal-rich primary envelope and accreted metal-poor stellar subcomponents.
    \item \textbf{Dynamically cold stellar shell:} Located at $R \approx 4.8\,R_{\mathrm{e}}$, the shell is blueshifted ($\vlos = -89\text{ km s}^{-1}$) relative to $\vsys$ and dynamically cold ($\sigma = 77.7\text{ km s}^{-1}$), characteristic of unrelaxed tidal debris \citep{Sanderson2013}. The blueshifted velocity of the stellar shell ($v = -89.01 \pm 13.05\text{ km s}^{-1}$) relative to $\vsys$ of the galaxy is consistent with the radial velocity vector near the orbital turning point (apocentre) being oriented towards the observer along the line of sight \citep{Merrifield1998}. Chemically, the stellar shell is very metal-poor ($[\mathrm{Z/H}] \unsim -1.32\text{ dex}$; $\sim 0.04\,Z_\odot$) with a solar $\alpha$-element abundance ($\aFe = 0.01 \pm 0.15\text{ dex}$). Importantly, its LW ($9.99 \pm 0.15\text{ Gyr}$) and MW ($10.07 \pm 0.04\text{ Gyr}$) ages and metallicities converge within uncertainties. The combination of old, low metallicity, and solar \aFe\, stellar population properties is characteristic of low-mass, low-efficiency dwarf galaxies where slow star formation allows Type~Ia SNe to build up $\text{Fe}$ over extended timescales, providing additional evidence for a single-epoch accretion origin via a dwarf satellite minor merger.
\end{enumerate}

\begin{figure*}
\centering
\includegraphics[width=\textwidth]{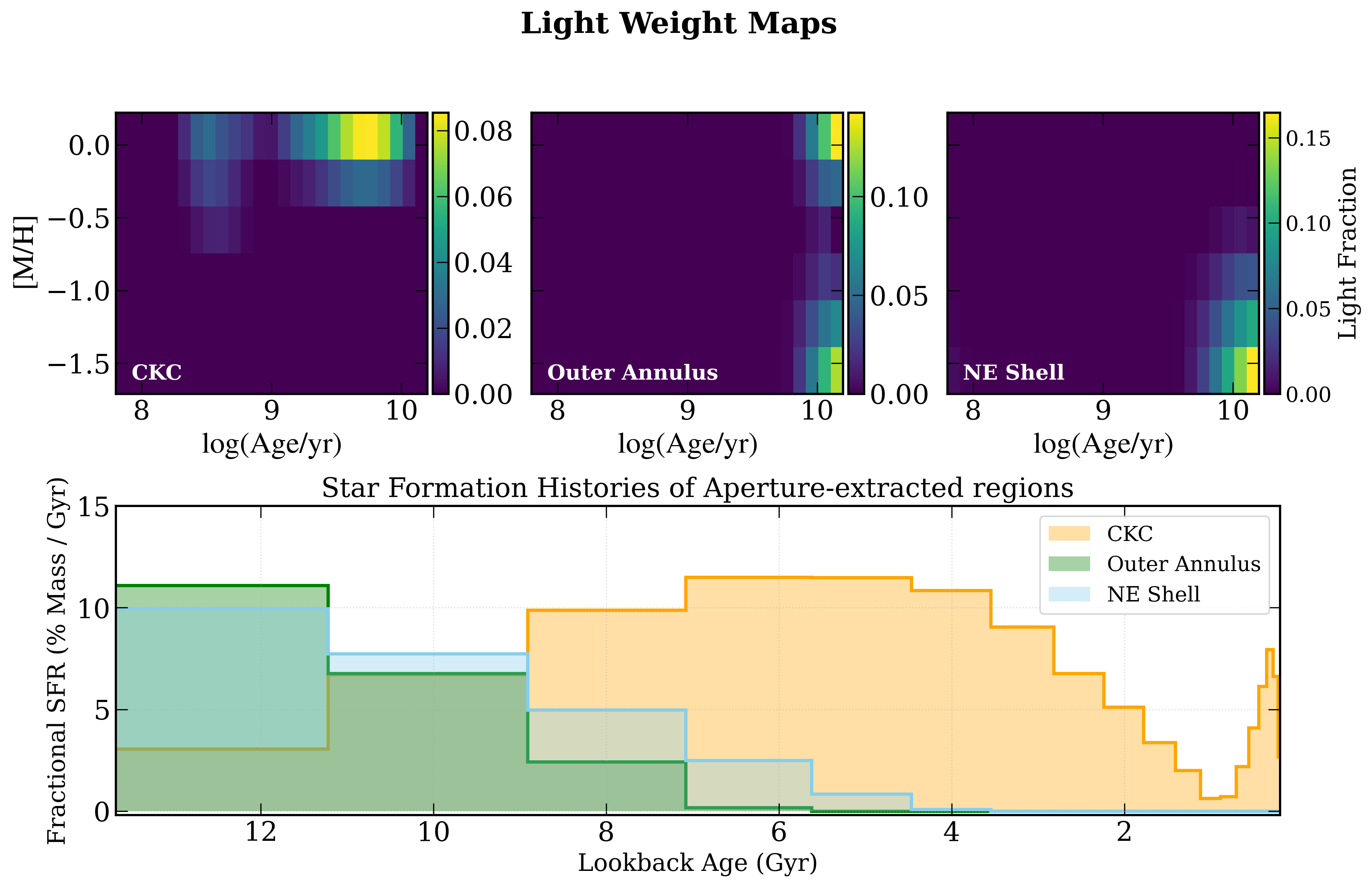}
\caption{Reconstructed star formation history of NGC~2865 using the light-weighted maps obtained from the p\textsc{pxf} fits to the integrated 1D aperture-extracted spectra from different regions in the galaxy.
\textbf{Top row:} Two-dimensional regularized light-weighted age--metallicity distributions ($\log(\mathrm{Age/yr})$ versus $[\mathrm{Z/H}]$). Colour bars indicate the fractional light contribution ($L_V$) per grid cell. The CKC region hosts an age bimodal but uniformly metal-rich population, the outer annulus hosts a uniformly ancient but metallicity bimodal population, while the NE Shell is uniformly old and metal poor.
\textbf{Bottom row:} Reconstructed comparative mass-weighted star formation histories presented as fractional star formation rate density ($\text{Fractional SFR} = \mathrm{d}F_{\mathrm{mass}}/\mathrm{d}t$, in $\% \text{ Mass / Gyr}$) as a function of lookback time ($t \ge 0\,\mathrm{Gyr}$). Colour coding is the same as in previous figures -- the CKC (orange), Outer Annulus (green), and NE Shell (skyblue). Note the prominent nuclear post-starburst tail ($t < 2\,\mathrm{Gyr}$) exclusive to the CKC, contrasting with the early-quenched main body and the single-epoch, ancient assembly ($t > 10\,\mathrm{Gyr}$) of the outer tidal shell.}
\label{fig:SFH}
\end{figure*}

\subsection{Star formation history}
\label{star_formation_history}
We show in Figure~\ref{fig:SFH} the SFH of the three aperture-extracted spectra, reconstructed from their LW maps, following the method described in Section~\ref{spectral_fitting}. The non-parametric SFH of the CKC region shows a prolonged secondary star-forming event spanning lookback ages of $\unsim 2.0 - 7.0 \text{ Gyr}$ ($\Delta t \unsim 5 \text{ Gyr}$), with metallicities reaching super-solar values ($[\text{Z/H}] \unsim +0.2 \text{ dex}$). This star formation timescale substantially exceeds the characteristic delay time for SNe~Ia (e.g., \citet{Maoz2014}; $\Delta t_{\text{SNe Ia}} \sim 0.5 - 1.0 \text{ Gyr}$), allowing iron-peak elements to be heavily incorporated into the star-forming gas over multiple stellar generations.

In contrast, the outer bulk of the galaxy experienced a rapid halo quenching after assembling over $70$ per~cent of its stellar mass in a primordial star-forming event at $t > 10\text{ Gyr}$, with the SFR declining to $< 0.5\% \text{ Mass / Gyr}$ for $t < 5\text{ Gyr}$. The LW map shows this early quenching, with LWs concentrated at ancient ages ($\log(\mathrm{Age/yr}) \unsim 10.0$). Yet, despite its uniformly ancient nature, it has a pronounced bimodal metallicity distribution, split between a near-solar subpopulation and a metal-poor tail. We account for this bimodality in the discussion Section, but remark about its lack of young or intermediate-age stars.

Likewise, the NE stellar shell region is populated exclusively by ancient stars that are very metal-poor, with its SF event strictly confined to ancient times ($t > 10\text{ Gyr}$). This region of the galaxy has not experienced any star formation in the last $t < 5\text{ Gyr}$. The absence of intermediate-age stars in the shell confirms that the tidal stream formed non-dissipatively from the stellar component of an accreted, metal-poor dwarf satellite.

\subsection{Dynamical modelling of NGC~2865}
\label{dynMod}
We leverage High SNR MUSE kinematics extending out to $2\,R_{\mathrm{e}}$ and the single stellar shell kinematics data point at $\unsim 10\text{ kpc}$, all together, extending out to $4.8\,R_{\mathrm{e}}$ to model the dynamics of NGC~2865. We combine these kinematics data with the high resolution surface brightness data from F606W-band \textit{HST}/ACS imaging parametrised using the \textsc{mge} method, a spatially varying stellar M/L ratios from our 2D p\textsc{pxf} map (see Figure~\ref{fig:spp_maps}) and a cosmologically motivated dark matter (DM) profile to model the dynamics of NGC~2865, using the axisymmetric Jeans Anisotropic Model (\textsc{\textsc{jam}}; \citealt{Cappellari2008, Cappellari2020}). Although NGC~2865 hosts kinematic substructures and outer shell debris, axisymmetric \textsc{jam} modelling is well-suited for recovering its intrinsic mass distribution. This is because \textsc{jam} fits the LOS second velocity moment ($V_{\rm rms}$), which directly traces the total gravitational potential and is inherently resilient to odd-moment kinematic perturbations and local phase-mixing \citep{Cappellari2008, Lablanche2012}. Furthermore, our dynamical modelling is overwhelmingly constrained by kinematics within $r \le 2\,R_{\mathrm{e}}$, while the shell, which evolves on the much longer dynamical timescales of the outer halo as an unrelaxed phase-wrapped structure, is dominated by its large measurement uncertainty (See Section~\ref{jam_data}).

\subsubsection{Stellar and Dark Matter mass parameterisation}
We use the surface luminosity density $\Sigma(R, \theta)$ which we parameterised as a sum of $N$ coaxial Gaussian components in Section~\ref{mge}. The formal representation is:
\begin{equation}
\Sigma(R, \theta) = \sum_{j=1}^{N} L_{0,j} \exp \left[ -\frac{1}{2 \sigma_j^2} \left( x'^2 + \frac{y'^2}{q_{j}^2} \right) \right]
\end{equation}
where $L_{0,j}$ is the central surface brightness, $\sigma_j$ is the dispersion along the major axis, and $q_{j}$ is the observed axial ratio of the $j$-th Gaussian component. Following \citet{Mitzkus2017}, we interpolate the empirical stellar mass-to-light ratio profile $(M_*/L)(R)$ obtained from p\textsc{pxf} (from the 2D $M_*/L$ map in Figure~\ref{fig:spp_maps}) at the scale length $\sigma_j$ of each \textsc{mge} component. We introduce a global initial mass function (IMF) mismatch parameter $\alpha_{\rm IMF} \equiv (M/L)_{\rm true} / (M_*/L)_{\text{p\textsc{pxf}}}$, which dynamically scales the stellar surface mass density:
\begin{equation}
\Sigma_{*, j} = \alpha_{\rm IMF} \cdot \Upsilon_{{\text{p\textsc{pxf}}}, j} \cdot L_{0,j}
\end{equation}
where $\Upsilon_{{\text{p\textsc{pxf}}}, j}$ represents the local, interpolated p\textsc{pxf}-derived stellar mass-to-light ratio for component $j$.

The dark matter halo component is modelled as a spherical Navarro-Frenk-White (NFW) \citet{Navarro1996} profile:
\begin{equation}
\rho_{\rm NFW}(r) = \frac{\rho_0}{\left( \frac{r}{r_{\rm s}} \right) \left( 1 + \frac{r}{r_{\rm s}} \right)^2}
\end{equation}
We establish the baseline halo scale parameters using the cosmological stellar-to-halo mass relation \citep[SHMR;][]{Girelli2020} and halo mass-concentration relations $c(M, z)$ \citep{Klypin2011, Child2018} corresponding to the total stellar mass $\log_{10}(M_* / M_\odot) = 11.01$. This yields a cosmologically predicted halo mass $\log_{10}(M_{200} / M_\odot) = 12.92$, concentration $c_{200} = 7.25$, scale radius $r_{\rm s} = 43.94\text{ kpc}$ ($239.75\arcsec$), and circular velocity at scale radius $V_{\rm circ}(r_{\rm s}) = 240.44\text{ km s}^{-1}$. The spherical NFW profile is expanded into a 12-component \textsc{mge} basis over the radial range $0.005 r_{\rm s} \le r \le 15 r_{\rm s}$ using Non-Negative Least Squares \citep{LawsonHanson1974}. The dark matter surface density profile is dynamically scaled during parameter inference by a dimensionless halo mass factor $\gamma_{\rm DM}$:
\begin{equation}
\Sigma_{\rm DM}(R) = \gamma_{\rm DM} \cdot \Sigma_{\rm DM, NFW}(R)
\end{equation}
This parameter also serves to effectively absorb any residual non-equilibrium contribution to the dynamics from the CKC and outer stellar shell debris.

\subsubsection{\textsc{jam} Modelling data}
\label{jam_data}
Under the assumptions of axisymmetry and cylindrical alignment of the velocity ellipsoid ($\overline{v_R v_z} = 0$), the second-order Jeans equations uniquely relate the spatial gradients of the total gravitational potential $\Phi_{\rm tot} = \Phi_* + \Phi_{\rm DM} + \Phi_\bullet$ to the stellar density $\rho_*$ and velocity dispersions ($\overline{v_R^2}, \overline{v_\phi^2}, \overline{v_z^2}$). Parameterising velocity anisotropy as a constant global profile $\beta_z \equiv 1 - \overline{v_z^2}/\overline{v_R^2}$, the projected LOS second velocity moment $V_{\rm rms, mod}$ for a galaxy viewed at inclination $i$ is calculated via:
\begin{equation}
V_{\rm rms, mod}^2(x, y) = \frac{1}{\Sigma_*(x, y)} \int_{-\infty}^{\infty} \rho_* \left( \overline{v_z^2} \sin^2 i + \overline{v_\phi^2} \cos^2 i \right) \mathrm{d}z
\end{equation}
The modelled velocity field is convolved with a circular Gaussian point spread function ($\text{FWHM} = 0.7\arcsec$, $\sigma_{\rm PSF} = 0.3\arcsec$) and integrated over $0.2\arcsec \times 0.2\arcsec$ spatial bins to match the MUSE observations.

The observed LOS second moment for each Voronoi bin is constructed from the p\textsc{pxf} mean velocity $V$ and dispersion $\sigma$ as $V_{\rm rms, obs} = \sqrt{V^2 + \sigma^2}$, with corresponding standard observational uncertainties propagated following the method in \citet{Mitzkus2017}\footnote{See eqn.~8 in their section 6.1} as:
\begin{equation}
\delta V_{\rm rms, obs} = \frac{\sqrt{(V \cdot \delta V)^2 + (\sigma \cdot \delta \sigma)^2}}{V_{\rm rms, obs}}
\end{equation}
We centred the spatial coordinates on the photometric nucleus and rotated the Voronoi-binned position coordinates by the major-axis $\text{PA}$ so that the $x$-axis lies along the major axis of the system before applying the \textsc{jam} modelling routine to our kinematics data.
For the outer shell data point ($R = 55.0\arcsec$), we adopt $V_{\rm rms, shell} = 118.22\text{ km s}^{-1}$ with an assigned uncertainty of $\delta V_{\rm rms, shell} = 16.85\text{ km s}^{-1}$.

\subsubsection{Bayesian MCMC parameter estimation}
\label{Bayesian}
Parameter space optimisation is conducted within a Bayesian inference framework over the $3\mathrm{D}$ vector $\theta = \{\beta_z, \gamma_{\rm DM}, \alpha_{\rm IMF}\}$. The likelihood function is defined as:
\begin{equation}
\ln \mathcal{L}(\theta) = -\frac{1}{2} \sum_{k=1}^{N_{\text{bins}}} \left[ \frac{V_{\rm rms, obs, k} - V_{\rm rms, mod, k}(\theta)}{\delta V_{\rm rms, obs, k}} \right]^2
\end{equation}

We adopt uniform priors over physically allowed intervals for anisotropy $\beta_z \in [-0.2, 0.6]$, dark matter scaling $\gamma_{\rm DM} \in [0.0, 15.0]$, and IMF mismatch $\alpha_{\rm IMF} \in [0.3, 3.0]$. However, we fix the values for inclination and $M_\bullet$ in our parameter estimation as detailed below. Specifically, we adopt an inclination of $i = 65^\circ$ from the much more extended (and settled) \textsc{H\,i} kinematic study of \citet{Schiminovich1995} rather than leaving it as a free parameter, since photometric and kinematic constraints from the outer stellar system in NGC~2865 show signs of disruption. Likewise, because the average spatial resolution of our seeing-limited MUSE kinematics ($\mathrm{FWHM} = 0.7\arcsec \sim 128\,\mathrm{pc}$) is significantly larger than the expected supermassive black hole (SMBH) sphere of influence ($r_{\mathrm{infl}} \equiv G M_\bullet / \sigma^2 \sim 0.065\arcsec \sim 12\,\mathrm{pc}$ for $\log_{10}(M_\bullet/M_\odot) \sim 8.37$; \citealt{Kormendy2013}), $M_\bullet$ cannot be uniquely constrained dynamically from our kinematic data. We therefore fix the central black hole mass to the value predicted by the empirical $M_\bullet - \sigma$ relation of \citet{Kormendy2013}, i.e., $\log_{10}(M_\bullet/M_\odot) \sim 8.37$.

The posterior probability distribution is sampled using 24 affine-invariant Markov Chain Monte Carlo (MCMC) chains via \textsc{emcee} \citep{ForemanMackey2013} for 4,000 steps following a 400-step burn-in phase.

\subsubsection{Parameter constraints and posterior distributions}
\begin{figure}
\centering
\includegraphics[width=\columnwidth]{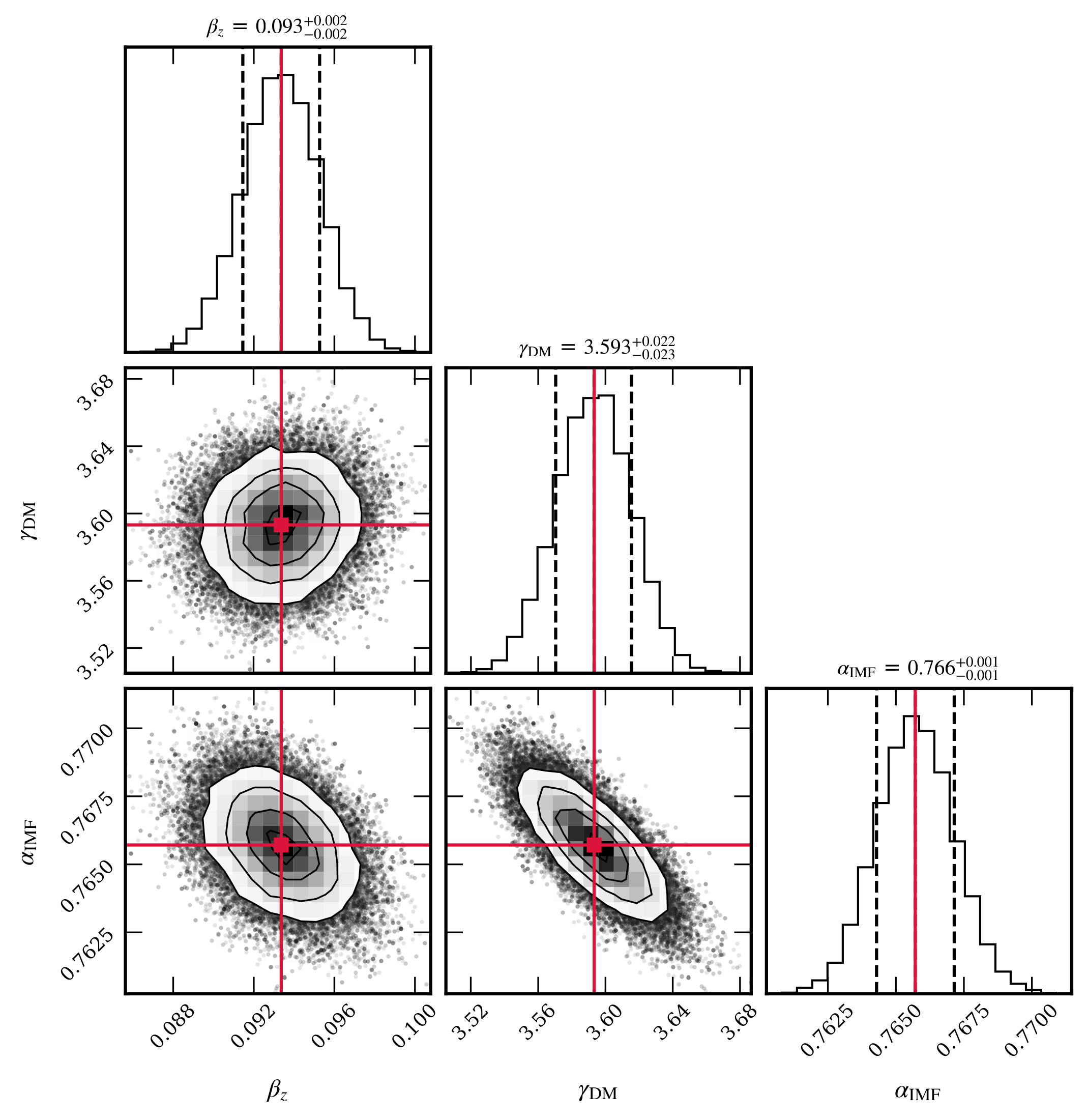}
\caption{Joint 2D posterior probability distributions and 1D marginal histograms for the 3D \textsc{jam} parameters ($\beta_z$, $\gamma_{\rm DM}$, $\alpha_{\rm IMF}$) with inclination, $i$ and $M_\bullet$ fixed as discussed in the text. Dashed lines indicate the 16th, 50th, and 84th percentiles.}
\label{fig:corner}
\end{figure}

The MCMC sampling yields well-converged, unimodal posterior probability distributions across all three free parameters. Parameter medians along with 16th and 84th percentile uncertainties are summarised in Table~\ref{tab:jam_results}, and the joint parameter posterior correlations are shown in Figure~\ref{fig:corner}.

\begin{table*}
\centering
\caption{Posterior parameter estimates for NGC~2865 derived from Bayesian \textsc{jam} MCMC fitting.}
\label{tab:jam_results}
\begin{tabular}{llcc}
\hline
\hline
Parameter & Description & Posterior Median & 16th / 84th Limits\\
\hline
$\beta_z$ & Velocity anisotropy & $0.093$ & $+0.002$ / $-0.002$ \\
$\gamma_{\rm DM}$ & Dark Matter halo scale factor & $3.593$ & $+0.022$ / $-0.023$ \\
$\alpha_{\rm IMF}$ & Stellar IMF mismatch parameter & $0.766$ & $+0.002$ / $-0.001$ \\
\hline
\end{tabular}
\end{table*}

The global velocity anisotropy $\beta_z = 0.093 \pm 0.002$ indicates a nearly isotropic velocity distribution, characteristic of fast-rotating early-type systems. The stellar IMF mismatch parameter is constrained to $\alpha_{\rm IMF} = 0.766 \pm 0.002$, consistent with a Chabrier-like \citep{Chabrier2003} initial mass function. The dark matter scaling factor reaches $\gamma_{\rm DM} = 3.59 \pm 0.02$, consistent with an elevated dark matter density normalisation relative to the cosmological prediction. 

\subsubsection{Radial mass decomposition and Dark Matter fractions}

Integrating the stellar and dark matter \textsc{mge} density profiles yields cumulative enclosed mass estimates at two characteristic galactocentric radii:
\begin{enumerate}
    \item Inner core ($1 R_{\rm e}$, $R = 11.5\arcsec \unsim 2.11\text{ kpc}$):
    \begin{itemize}
        \item Enclosed Stellar mass: $M_*(< 11.5\arcsec) = 2.94 \times 10^{10}\,M_\odot$
        \item Enclosed Dark Matter mass: $M_{\rm DM}(< 11.5\arcsec) = 1.15 \times 10^{10}\,M_\odot$
        \item Total enclosed mass: $M_{\rm tot}(< 11.5\arcsec) = 4.09 \times 10^{10}\,M_\odot$
        \item Dark Matter fraction: $f_{\rm DM}(< 11.5\arcsec) = 28.05\%$
    \end{itemize}
    \item Outer Shell ($R = 55.0\arcsec \unsim 10.08\text{ kpc}$):
    \begin{itemize}
        \item Enclosed Stellar mass: $M_*(< 55.0\arcsec) = 7.72 \times 10^{10}\,M_\odot$
        \item Enclosed Dark Matter mass: $M_{\rm DM}(< 55.0\arcsec) = 2.10 \times 10^{11}\,M_\odot$
        \item Total enclosed mass: $M_{\rm tot}(< 55.0\arcsec) = 2.88 \times 10^{11}\,M_\odot$
        \item Dark Matter fraction: $f_{\rm DM}(< 55.0\arcsec) = 73.08\%$
    \end{itemize}
\end{enumerate}

\section{Discussion and Conclusion}
\label{discuss}
\subsection{Progenitor Mass and Baryonic Merger Ratio}
\label{prog_mass}
We implement a semi-empirical mass reconstruction to infer the progenitor mass from the detected outer residual flux. We correct the shell excess light for the intrinsic galaxy residual and apply the localised spectroscopic stellar M/L constraints. We find that the excess flux fraction in the shell dominated region ($40.0\arcsec \le R \le 65.0\arcsec$) is $\unsim 3.7\%$ of the total integrated host galaxy luminosity $L_{\text{tot}} \unsim 2.436 \times 10^{10} L_\odot$. This corresponds to a shell stellar mass of \[M_{*, \text{shell}} = 3.14 \times \left(0.037 \times 2.436 \times 10^{10} L_\odot\right) \unsim 2.83 \times 10^9 M_\odot.\] However, numerical N-body simulations of shell galaxy formation \citep[e.g.]{Quinn1984, Dupraz1986, Pop2018} show that outer visible shells typically contain only a fraction ($f_{\text{strip}} \unsim 40\% - 60\%$) of the progenitor's initial stellar mass, with the remaining dispersed into the diffuse halo background. Accounting for this undetected mass, we infer a total pre-disruption progenitor stellar mass of  ($M_{*, \text{sat}}$) estimated as: 
\[
\begin{aligned}
M_{\star,\text{sat}} &= \frac{M_{\star,\text{shell}}}{f_{\text{strip}}} \\
&\approx (4.72\text{--}7.08) \times 10^9 M_\odot \quad (\text{for } f_{\text{strip}} \in [0.40, 0.60]).
\end{aligned}
\]
In the limiting case where up to $100\%$ of stripped stars reside within the outer shell aperture, $M_{*, \text{sat, min}} \approx 2.83 \times 10^9 M_\odot$. This implies that, relative to the pre-merger host, an intermediate minor merger event with at least mass ratio of $\mu \unsim 1:20 \text{ to } 1:12$ is most likely to have been responsible for the present-day stellar shells in NGC~2865.

We note that our derived pre-merger mass ratio range represents purely the \emph{stellar} mass ratio of the interacting systems. Given that the progenitor was gas-rich--as evidenced by the low mass-to-light ratio in the shell region ($(M/L)_{*, \mathrm{shell}} = 3.14\,M_\odot/L_\odot$) and the extended cold gas features in NGC~2865--its initial gas fraction ($f_{\mathrm{gas}} \unsim M_{\mathrm{gas}} / M_{\mathrm{baryonic}}$) was likely substantial. For typical dwarf late-type progenitors in this mass regime, $M_{*, \mathrm{sat}} \unsim 5\text{--}8 \times 10^9\,M_\odot$, with $f_{\mathrm{gas}} \unsim 0.25$--$0.40$ \citep{Bradford2015, Catinella2018}, the total pre-collision baryonic mass of the satellite increases to:
\[
\begin{aligned}
M_{\text{bary},\text{sat}} &= \frac{M_{\star,\text{sat}}}{1 - f_{\text{gas}}} \\
&\approx (6.6\text{--}12.7) \times 10^9 M_\odot \quad (\text{for } f_{\text{gas}} \in [0.25, 0.40])
\end{aligned}
\]
elevating the effective interaction scale to a baryonic mass ratio of $\mu_{\mathrm{baryonic}} \unsim 1:14$ to $1:7$. While the collisionless stellar component phase-wrapped into the sharp optical caustics isolated by our \textsc{mge} modelling, the dissipative gas reservoir would have undergone rapid angular momentum loss, funnelling centrally to fuel the post-starburst population in the host nucleus. Consequently, while the optical shells record a dynamically minor stellar accretion event, the overall interaction represents an intermediate-scale wet merger in the total baryonic budget.

We gain further insight into the nature of the disrupted satellite through the measured kinematics of the NE shell caustic at $R \sim 4.8\,R_{\mathrm{e}}$. We measure a LOS velocity dispersion $\sigma_{\mathrm{shell}} = 77.7 \pm 20.82\,\mathrm{km\,s^{-1}}$ and a streaming velocity of $\Delta v \unsim -75\,\mathrm{km\,s^{-1}}$ relative to the galaxy core.
To capture the total kinetic energy scale of the rotating tidal debris, we adopt the total kinematic scale estimator framework:
\begin{equation}
S_K = \sqrt{\sigma^2 + K V^2}
\end{equation}
generalised and applied in \citet{Weiner2006, Kassin2007, Zaritsky2008, Cortese2014, Graham2017}. As detailed by \citet{Graham2017}, the coefficient $K$ parameterises kinetic energy partitioning between random motion in three spatial degrees of freedom ($3\sigma^2$) and the ordered stream motion ($V^2$). Applying $K = 0.5$ ($S_{0.5} = \sqrt{\sigma^2 + 0.5 (\Delta v)^2}$) yields $S_{0.5} \unsim 94.9\,\mathrm{km\,s^{-1}}$. Taking the scalar invariant limit $K = 1.0$ ($V_{\mathrm{rms}} = \sqrt{\sigma^2 + (\Delta v)^2}$) yields $S_{1.0} \unsim 109.4\,\mathrm{km\,s^{-1}}$. \citet{Cortese2014} already showed that this estimator yields a less biased dynamical scaling relation between the kinematics and baryonic content of galaxies especially in the low-mass gas-rich regime. In the intermediate/dwarf galaxy regime ($M_* \lesssim 10^{10} M_\odot$), the Faber-Jackson relation scales as $L \propto \sigma^2$ \citep[e.g.][]{Davies1983, Matkovic2005}. Replacing $\sigma$ with $S_{0.5}$ or $S_1$ in this scaling relation yields a total pre-disruption progenitor mass of $M_{*,\text{sat}} \sim (3.6\text{--}7.1) \times 10^9\,M_\odot$, consistent with the photometric estimate from \textsc{mge} modelling.

\subsection{Chemo-dynamical differentiation and star formation histories}
\label{chemo}
In this work, we have identified three distinct chemo-dynamical regions within NGC~2865: 
\begin{enumerate}
    \item \textbf{The CKC ($r < 0.3\,R_{\mathrm{e}}$):} this region is characterised by high stellar dispersion ($\sigma = 159.9 \pm 2.43\,\mathrm{km\,s^{-1}}$), a super-solar metallicity ($[\mathrm{Z/H}]_M = +0.17 \pm 0.01\,\mathrm{dex}$; $[\mathrm{Z/H}]_L = +0.15 \pm 0.02\,\mathrm{dex}$), a relatively young light-weighted age ($9.43 \pm 0.02\,\mathrm{Gyr}$), and a low stellar mass-to-light ratio ($M_*/L_V = 3.20$).
    \item \textbf{The host outer annulus ($1\text{--}2\,R_{\mathrm{e}}$):} This region which dominates the galactic halo, exhibits the highest velocity dispersion ($\sigma = 168.1 \pm 4.26\,\mathrm{km\,s^{-1}}$), hosts an old coeval population (Mass-weighted age $= 10.12 \pm 0.02\,\mathrm{Gyr}$; Light-weighted age $= 10.10 \pm 0.05\,\mathrm{Gyr}$), with a sub-solar metallicity ($[\mathrm{Z/H}]_M = -0.37 \pm 0.04\,\mathrm{dex}$), and an elevated mass-to-light ratio ($M_*/L_V = 5.53$).
    \item \textbf{The NE shell debris ($R \unsim 4.8\,R_{\mathrm{e}}$):} Positioned in the extreme outer halo, the shell structure is kinematically cold ($\sigma = 77.7 \pm 20.82\,\mathrm{km\,s^{-1}}$), old ($10.07 \pm 0.04\,\mathrm{Gyr}$), extremely metal-poor ($[\mathrm{Z/H}]_M = -1.32 \pm 0.07\,\mathrm{dex}$), and has a low $M_*/L_V = 3.14$.
\end{enumerate}

The $2\text{D}$ stellar population maps (see Figure~\ref{fig:spp_maps} b \& e) clearly illustrate a steep negative radial metallicity gradient from super-solar central values out to sub-solar metallicities in the halo regions. Steep gradients of this nature cannot be produced via purely dissipationless (dry) major mergers, which efficiently flatten radial abundance gradients through phase-space mixing \citep{DiMatteo2009}. Rather, the super-solar metallicity core superimposed on an intermediate-metallicity host implies a past dissipative (wet) accretion event that funnelled gas into the nuclear region, driving localised self-enrichment \citep{Hopkins2009}.

Furthermore, we find that the three subregions have different star formation histories and assembly timelines (see Figure~\ref{fig:SFH}). The CKC shows an extended, multi-phase SFH. While an initial primordial population was established at $t_{\mathrm{lookback}} > 10\,\mathrm{Gyr}$, the core experienced a massive secondary starburst peaking between $t_{\mathrm{lookback}} \unsim 4\text{ and } 7\,\mathrm{Gyr}$, contributing a fractional SFR of $\sim 11-12\%\,\mathrm{Mass\,Gyr^{-1}}$. Crucially, low-level star-forming activity persisted down to $t_{\mathrm{lookback}} \sim 1-2\,\mathrm{Gyr}$, accompanied by a minor recent starburst spike ($t_{\mathrm{lookback}} < 1\,\mathrm{Gyr}$). This intermediate-age stellar population accounts for the offset between the CKC's light-weighted age ($9.43\,\mathrm{Gyr}$) and mass-weighted age ($9.75\,\mathrm{Gyr}$), as well as the presence of residual $\mathrm{H}\alpha$ emission lines in its 1D spectrum (see top panel in Figure~\ref{fig:spectra_fits}).

In stark contrast to the CKC region, the outer host halo exhibits a unimodal, early-burst SFH. Over $70\%$ of its total stellar mass was assembled prior to $t_{\mathrm{lookback}} \sim 10\,\mathrm{Gyr}$ ($z \gtrsim 2$), with star formation quenching rapidly by $t_{\mathrm{lookback}} \sim 7\,\mathrm{Gyr}$. This early shutdown is reflected in the perfect alignment between its light-weighted ($10.10\,\mathrm{Gyr}$) and mass-weighted ($10.12\,\mathrm{Gyr}$) ages, as well as its tight, old distribution in the 2D age--metallicity grid. This behaviour matches classical ``monolithic-like'' high-redshift formation scenarios for massive early-type galaxy host halos.

Yet, this region also shows a bimodal metallicity distribution centred at $[M/\text{H}] \approx -0.71$ and $-0.37$. Importantly, our dynamical mass modelling indicates that NGC~2865 is consistent with a moderately high inclination ($i=65^\circ$; see Section~\ref{Bayesian}). The nearly edge-on orientation maximises the LOS path length through the principal merger plane, in which both the gas-dissipative CKC and the phase-space shell caustics reside. This causes the projected aperture of the outer annulus to experience maximum LOS superposition between the midplane shell system and the extended host halo. Because projection along the LOS integrates 3D radii $r = \sqrt{R^2 + s^2} \ge R$, the compact central CKC ($r \lesssim 3\arcsec$) cannot contribute light outward into the outer annulus ($R_{\text{OA}} > R_{\text{CKC}}$). Rather, for an edge-on orientation, the sightline through the outer annulus intersects the extended merger plane at $r \ge R_{\text{OA}}$, sampling a superposition of the metal-enriched ($[\mathrm{Z/H}] \unsim -0.37$) midplane component, which represents either the outer extension of the dissipative disc or tidally ejected shell debris, and the surrounding, metal-poor ($[\mathrm{Z/H}] \approx -0.71$) host halo. Alternatively, this double metallicity peak is consistent with numerical weight-splitting across discrete \textsc{emiles} grid nodes for a population with intermediate mean metallicity ($[\mathrm{Z/H}] \unsim -0.5$) or elevated $[\alpha/\text{Fe}]$ abundance ratios relative to the solar-neighborhood empirical baseline.

The shell debris is dominated by an ancient ($10.07\,\mathrm{Gyr}$), metal-poor ($[\mathrm{Z/H}] \unsim -1.32\,\mathrm{dex}$) stellar population whose star formation declined steadily from $t_{\mathrm{lookback}} \sim 12\,\mathrm{Gyr}$ to complete quenching by $t_{\mathrm{lookback}} \sim 4\,\mathrm{Gyr}$. The absolute lack of young ($\lesssim 2\,\mathrm{Gyr}$) light weight in the shell grid suggests that the accretion of this progenitor was predominantly ``dry'' (gas-poor) or that its gas was stripped and ionised during interaction with the host halo, consistent with the prominent ionised gas emission lines observed in the shell's integrated spectrum.

The $\alpha$-element abundance ratio $[\alpha/\mathrm{Fe}]$ acts as a chemical clock, tracking the relative timescale of star formation ($\tau_{\mathrm{SF}}$) against the delay time of iron-peak enrichment from SNe~Ia ($\tau_{\mathrm{Ia}} \unsim 0.5\text{--}1.0\,\mathrm{Gyr}$. 
Despite the  high total metallicity ($[\mathrm{Z/H}] = +0.17\,\mathrm{dex}$) of the CKC region, it has a solar $[\alpha/\mathrm{Fe}]$ ratio ($[\alpha/\mathrm{Fe}] = +0.03 \pm 0.15\,\mathrm{dex}$. This confirms that the nuclear starburst was not an instantaneous burst, but rather an extended star formation event ($\tau_{\mathrm{SF}} \gtrsim 1\,\mathrm{Gyr}$) where SN Ia ejecta enriched the star-forming gas with iron prior to final quenching.

The outer annulus region has an elevated $[\alpha/\mathrm{Fe}]$ ratio ($\alpha$-enhanced; $[\alpha/\mathrm{Fe}] = +0.19 \pm 0.15\,\mathrm{dex}$) which shows that star formation occurred on a short timescale ($\tau_{\mathrm{SF}} < \tau_{\mathrm{Ia}}$), quenching rapidly before SNe Ia could deposit Fe-peak elements into the interstellar medium. This rapid starburst explains the high mass-to-light ratio ($M_*/L_V = 5.53$) characteristic of an unperturbed, passive early-type stellar halo.

Viewing the shell as the disrupted remnant of a low-mass system naturally explains its chemical composition: near-solar $[\alpha/\mathrm{Fe}]$ ($[\alpha/\mathrm{Fe}] = +0.01 \pm 0.15\,\mathrm{dex}$) at low metallicity ($[\mathrm{Z/H}] = -1.32\,\mathrm{dex}$) points to extended, inefficient star formation in a shallow potential well. In this regime, supernova feedback continuously ejects metal-enriched gas, while delayed SNe~Ia enrich the residual star-forming medium over $\sim 2\text{--}4\,\mathrm{Gyr}$ \citep{Matteucci1990,Recchi2001,Tolstoy2009}.

\subsection{Dark matter mass distribution and dynamical constraints from \textsc{jam}}
Measurements of the central dark matter fraction ($f_{\rm DM}$) provide a critical probe into the central gravitational potential and assembly history of ETGs. Within the empirical framework established by the ATLAS$^{3D}$ survey, local ETGs exhibit overwhelmingly baryon-dominated centres, with a median dynamical DM fraction of $f_{\rm DM}(\le R_e) \unsim 13\%$ and $\unsim 90\%$ of systems containing $f_{\rm DM} < 21\%$ under standard dynamical modelling \citep{Cappellari2013}. In contrast, cosmological hydrodynamical simulations such as the IllustrisTNG suite systematically predict higher central DM contributions-typically $f_{\rm DM}(\le r_{\rm half}) \ge 50\%$ for intermediate-to-high mass ETGs-primarily driven by differences in baryonic feedback efficiency, star formation histories, and numerical resolution during halo assembly \citep{Lovell2018}. In this work, we measure a DM fraction of $f_{\rm DM}(\le R_e) \unsim 28\%$ in NGC~2865, placing it firmly in the baryon-dominated regime typical of local ETGs. Moving outward, the DM fraction increases steeply to $\sim 73\%$ at $4.8\,R_e$. This radial rise reflects the intrinsic transition from a baryon-dominated core to a DM-dominated outer halo (arising from the steep radial decline of the stellar surface density relative to the extended DM halo), further amplified by an elevated DM halo scaling normalisation ($\gamma_{\rm DM} \sim 3.6$). This outer DM fraction of $f_{\rm DM}(\le 4.8\,R_e) \unsim 73\%$ is in close agreement with wide-field observational constraints at $5\,R_e$ in nearby ETGs. Globular cluster kinematic studies from the SLUGGS survey report a median DM fraction of $f_{\rm DM}(\le 5\,R_e) \unsim 60\text{--}70\%$ for intermediate-mass ETGs ($M_* \unsim 10^{10.8}~M_\odot$), extending up to $\unsim 80\%$ in high-mass systems \citep{Alabi2016, Alabi2017}. Furthermore, our measurement rules out a ``DM-poor'' outer halo ($f_{\rm DM} \lesssim 40\%$) seen in some ordinary elliptical galaxies probed via planetary nebulae \citep{Romanowsky2003, Napolitano2009}. Interestingly, while cosmological hydrodynamical simulations such as IllustrisTNG systematically overpredict the inner DM fraction within $1\,R_e$, their extended halo predictions at $5~r_{\rm half}$ ($f_{\rm DM} \unsim 70\text{--}80\%$) show robust convergence with our observed outer DM fraction \citep{Lovell2018}, showing that simulation-observation tensions are strictly confined to the baryonic-dominated inner core.

The substantially elevated $\gamma_{\rm DM}$ reflects a combination of physical halo modifications and modelling degeneracies inherent to intermediate wet merger remnants with pronounced kinematic substructures. These halo modifications may stem from astrophysical processes such as dissipative gas inflows during the merger, which funnel significant baryonic mass into the central core, driving adiabatic contraction of the dark matter halo \citep{Gnedin2004} and increasing the central concentration beyond dark-matter-only expectations ($c_{200} > 7.25$). Other contributing factors include an offset of the galaxy from the median SHMR \citep[e.g.,][]{Matthee2017} and systematic deviations introduced by holding the NFW scale radius ($r_s = 43.94\text{ kpc}$) fixed during modelling. $\gamma_{\rm DM}$, therefore, acts as an effective normalisation parameter that absorbs these central profile modifications. Furthermore, it accounts for systematic artefacts typical of unrelaxed merger remnants, including LOS velocity dispersion inflation caused by kinematically unrelaxed debris \citep{Cox2006}, departures from steady-state dynamical equilibrium, and potential spatial variations in the stellar initial mass function.

Our independent evaluation of the $h_3$ \& $h_4$ clearly shows that the elevated halo normalisation is not an artefact of the classical mass-anisotropy ($\gamma\text{--}\beta_z$) degeneracy \citep{Thomas2007a}. The velocity skewness remains negligible across all spatial regions ($\vert{}h_3\vert{} \le 0.016$), ruling out asymmetric kinematic contamination. Meanwhile, the velocity kurtosis shows weakly positive values within the CKC region ($h_4 = 0.0319 \pm 0.0099$ at $r < 0.3 R_{\rm e}$) and outer annulus ($h_4 = 0.0237 \pm 0.0143$ at $1\text{--}2 R_{\rm e}$), before dropping to near-zero in the NE shell ($h_4 = -0.0046 \pm 0.0043$ at $R \sim 4.8 R_{\rm e}$). These small, positive $h_4$ values indicate a subtle radial orbit preference \citep{Bender1994} that is quantitatively consistent with our global fitted near-isotropic anisotropy parameter ($\beta_z = 0.093$). The observational exclusion of extreme orbital anisotropy ($\beta_z \ll 0$ or $\beta_z \gg 0$) confirms that orbital configuration cannot exclusively account for the gravitational potential gradient, establishing that the elevated $\gamma \unsim 3.59$ parameter physically reflects an increased dark matter mass contribution.

Disentangling physical dark matter halo mass from stellar population variations and kinematic degeneracies requires evaluating the mass mismatch parameter $\alpha_{\rm IMF} \equiv (M/L)_{\rm true} / (M_*/L)_{\text{p\textsc{pxf}}}$. Our derived value of $\alpha_{\mathrm{IMF}} = 0.766 \pm 0.002$ confirms a standard Chabrier/Kroupa-like initial mass function, consistent with empirical expectations for early-type galaxies at $\sigma \sim 160\text{ km s}^{-1}$ \citep[e.g.][]{Cappellari2012, Tortora2013, Smith2020}.

Additionally, we have verified that our mass decomposition is insensitive to keeping the inclination fixed by comparing our fiducial model ($i$ fixed at $65^\circ$ and fixed $M_\bullet$) with a test JAM MCMC run where $i$ is allowed to vary freely within the physically motivated interval $i \in [i_{\rm min}, 90^\circ]$ (where $\cos i_{\rm min} = \min(q_{\rm obs})$). In this free-inclination run, the posterior distribution for $i$ piles up against the $90^\circ$ MGE deprojection boundary at $i = 89.11^{+0.63}_{-0.97}\,\mathrm{deg}$, which is typical of systems with non-axisymmetric perturbations \citep{Lablanche2012}. Adopting this near-edge-on orientation would imply a geometrically unstable configuration in which the settled cold gas disc is misaligned from the equatorial plane of the galaxy by $\sim 24^\circ$, further supporting our choice of $i = 65^\circ$. A comparison of the JAM MCMC parameters for both cases (fixed and free inclination) shows remarkable consistency, reinforcing earlier findings \citep[e.g.,][]{Thomas2007b, Lablanche2012, Li2016} that dynamical modelling of post-merger and perturbed systems recovers enclosed mass more reliably than the viewing geometry. Specifically, lowering $i$ from $89.11^\circ$ to $65^\circ$ induces only minor shifts in vertical velocity anisotropy ($\beta_z = 0.070 \to 0.093$) and dark matter halo normalisation ($\gamma_{\mathrm{DM}} = 3.43 \to 3.59$), while leaving $\alpha_{\mathrm{IMF}}$ ($0.768$ vs.\ $0.766$) and the enclosed dark matter fraction $f_{\mathrm{DM}}$ (within $<1\%$) virtually unchanged, and the reproduced $V_{\mathrm{rms}}$ maps visually indistinguishable.

\subsection{Assembly paths for NGC~2865}
\label{assembly_paths}
A primary aim of this work is to use the evolutionary history of NGC~2865 to distinguish between the competing physical mechanisms that are capable of generating its extended stellar shells alongside its CKC \citep{Hernquist1992, McDermid2006}. Our combined photometric, kinematic, stellar population and dynamical diagnostic suite enables us to explicitly rule out three conventional formation channels before evaluating the remaining viable assembly paths. As it is typical with modern IFU spectroscopic studies of shell galaxies \citep[e.g.,][]{Alabi2020, Fensch2020}, we do not have complete azimuthal coverage of the entire system of stellar shells in NGC~2865 due to surface brightness limitations. However, \citet{Quinn1984, Pop2018} showed that a single accretion event is able to produce a system of stellar shells, with the stars from the disrupted satellite phase-wrapping at the orbital apocentres. We therefore use the brightest stellar shell that we have observed in this work as a proxy for such a single accretion event, while admitting that a multiple accretion history is also possible. 

\subsubsection{Excluded Formation Channels}

\begin{enumerate}
    \item \textbf{Major dissipationless merger channel ($\mu \sim 1:1 - 1:2$):} 
    A major dissipationless merger between two evolved early-type galaxies is fundamentally inconsistent with our observational dataset. First, phase-space mixing during a major collision efficiently flattens radial stellar population gradients \citep{DiMatteo2009}, whereas NGC~2865 exhibits an extreme radial metallicity gradient spanning $\Delta [\mathrm{Z/H}]_M \approx 1.5\,\mathrm{dex}$ from the super-solar core ($[\mathrm{Z/H}]_M = +0.17 \pm 0.01\,\mathrm{dex}$) to the metal-poor NE shell ($[\mathrm{Z/H}]_M = -1.32 \pm 0.07\,\mathrm{dex}$). Second, a major merger would lead to violent dynamical relaxation of the primary halo, destroying the cold, coherent shell caustics at $R \sim 4.8\,R_{\mathrm{e}}$ ($\sigma = 77.7\,\mathrm{km\,s^{-1}}$).

    \item \textbf{Pure internal secular evolution and recycled stellar mass loss:} 
    Internal secular processes (e.g., bar- or disc-driven gas inflow, cooling flows, or re-accretion of internal stellar mass loss) cannot account for the global chemo-dynamical structure of NGC~2865. Although gas shed internally by host stars would naturally share the systemic velocity and co-rotating angular momentum of the stellar body (consistent with the negligible velocity offset ($\Delta v = -3.9 \pm 4.0\text{ km s}^{-1}$) between the CKC and the outer annulus), such internal gas would settle into the equatorial plane aligned with the stellar kinematic major axis ($\mathrm{PA}_{\mathrm{global}} \approx 146^\circ$). Instead, both the extended MUSE $\mathrm{H}\alpha$ velocity field ($\mathrm{PA}_{\mathrm{gas}} \approx 105^\circ\text{--}130^\circ$) and the outer neutral $\mathrm{H\,\textsc{i}}$ ring ($\mathrm{PA}_{\mathrm{H\,\textsc{i}}} = 130^\circ \pm 5^\circ$, surrounding a central $\mathrm{H\,\textsc{i}}$ cavity; \citealt{Schiminovich1995}) exhibit a coherent but modest $\sim 15^\circ\text{--}20^\circ$ kinematic misalignment relative to the stars, requiring external gas accretion and tidal torque deposition. Moreover, even if a nuclear disc or bar-like substructure is present in the core (see Section~\ref{kinematics}), continuous, gradual mass loss from an aging, quenched spheroid cannot account for the delayed, synchronized secondary starburst peaking at $t_{\mathrm{lookback}} \sim 4\text{--}7\text{ Gyr}$ following several Gyr of host quiescence. Finally, internal secular processes cannot generate discrete, dynamically cold stellar shell caustics at $R \sim 4.8\,R_e$, which strictly require the accretion and radial phase-wrapping of collisionless satellite debris \citep{Quinn1984, Sanderson2013}.

    \item \textbf{Direct accretion of a pre-enriched, super-solar satellite clump:} 
    An assembly path in which the CKC was formed externally inside a satellite and accreted ``readymade'' as a dry stellar clump is physically disproven by the mass-metallicity relation \citep{Tremonti2004, Gallazzi2005}. A satellite with a total mass matching the CKC's dynamical budget ($M_* \lesssim 10^{10}\,\mathrm{M_\odot}$) cannot evolve to a super-solar metallicity ($[\mathrm{Z/H}] = +0.17\,\mathrm{dex}$) in isolation. Moreover, the broad secondary starburst peak in the CKC's star formation history between $t_{\mathrm{lookback}} \unsim 4\text{ and } 7\,\mathrm{Gyr}$ coupled with its depressed $M_*/L_V = 3.20$ and solar $[\alpha/\mathrm{Fe}] = +0.03 \pm 0.15\,\mathrm{dex}$, requires localised, in-situ starburst with self-enrichment inside a deep potential well rather than the passive accretion of an ancient stellar system.
\end{enumerate}

\subsubsection{Viable assembly scenarios: single vs. two-stage assembly}
\label{viable_scenarios}
Having eliminated dry major mergers, secular evolution, and pre-enriched satellite accretion, the physical state of NGC~2865 narrows to two plausible scenarios:

\begin{description}
    \item[\textbf{Scenario A: Single gas-rich intermediate merger:}] 
    A single gas-rich satellite accretion ($M_{*, \mathrm{prog}} \unsim 6 \times 10^9\,\mathrm{M_\odot}$, $f_{\mathrm{gas}} \unsim 25-40\%$, $[\mathrm{Z/H}] \unsim -1.32\,\mathrm{dex}$) on a low-angular-momentum orbit ($e \gtrsim 0.8$) can account for both structural anomalies. During pericentric passage ($t_{\mathrm{lookback}} \unsim 5-6\,\mathrm{Gyr}$), hydrodynamic shocks and tidal torques would have decoupled the satellite's cold gas from its $10\,\mathrm{Gyr}$ old stellar component. This gas is then funnelled into the host core ($r < 0.3\,R_e$), mixing with pre-existing host gas and undergoing closed-box self-enrichment inside the deep potential well ($\sigma \approx 160\text{ km s}^{-1}$) to reach $[\mathrm{Z/H}] = +0.17\text{ dex}$ while maintaining its overall angular momentum. Specifically, elevating the accreted gas from $[\mathrm{Z/H}]_i \approx -1.32\text{ dex}$ ($Z_i \approx 0.05\,Z_\odot$) to a mean stellar metallicity of $+0.17\text{ dex}$ ($\langle Z_* \rangle \approx 1.48\,Z_\odot$) in a closed box with a standard Chabrier-like net metal yield ($y \approx 1.5\text{--}2.0\,Z_\odot$; \citealt{Vincenzo2016}) requires converting $\sim 90\text{--}99\%$ of the central gas reservoir into stars. For the $\sim (1\text{--}3) \times 10^9\,M_\odot$ of gas funnelled into the core (after accounting for the $1.2 \times 10^9\,M_\odot$ outer $\mathrm{H\,\textsc{i}}$ ring) and a nuclear star formation rate of $\mathrm{SFR} \sim 0.5\text{--}1.5\,M_\odot\text{ yr}^{-1}$ (corresponding to the peak fractional SFR of $\sim 11\text{--}12\%\text{ Mass Gyr}^{-1}$ in Figure~\ref{fig:SFH}, or a gas depletion time $\tau_{\mathrm{dep}} \sim 0.8\text{--}1.5\text{ Gyr}$), near-complete gas consumption and self-enrichment require $\tau_{\mathrm{enrich}} \approx 2.3\,\tau_{\mathrm{dep}} \sim 2\text{--}3.5\text{ Gyr}$. This timescale directly matches the $\sim 3\text{ Gyr}$ starburst peak ($t_{\mathrm{lookback}} \sim 4\text{--}7\text{ Gyr}$) within the extended $\Delta t \sim 5\text{ Gyr}$ ($t_{\mathrm{lookback}} \sim 2\text{--}7\text{ Gyr}$) nuclear star-forming episode recovered in Sections~\ref{star_formation_history} and~\ref{chemo}, and substantially exceeds the SNe~Ia delay time ($\tau_{\mathrm{Ia}} \sim 0.5\text{--}1.0\text{ Gyr}$; \citealt{Maoz2014}), allowing delayed SNe~Ia to dilute the initial SN~II $\alpha$-enhancement down to solar values ($[\alpha/\mathrm{Fe}] = +0.03\text{ dex}$). Simultaneously, the satellite's collisionless stars expanded to apocentre orbital turnaround points ($R \sim 4.8\,R_{\mathrm{e}}$), forming the cold, metal-poor shell caustics. The galactic isolation of NGC~2865 provided the quiet environment required for these outer shell caustics to survive unperturbed for several Gigayears.

    \item[\textbf{Scenario B: Two-stage sequential assembly history:}] In this framework, the host galaxy ($M_{*,\mathrm{host}} \unsim 10^{11}\,\mathrm{M}_\odot$) underwent a dissipative intermediate merger at $t_{\mathrm{lookback}} \unsim 4\text{--}7\,\mathrm{Gyr}$, where a gas-rich companion was fully absorbed at small radii to fuel the CKC starburst and establish the super-solar core. Subsequently, at $t_{\mathrm{lookback}} \unsim 1\text{--}2\,\mathrm{Gyr}$, NGC~2865 accreted a distinct, ancient, metal-poor dwarf satellite ($M_{*,\mathrm{prog}} \unsim 6 \times 10^{9}\,\mathrm{M}_\odot$; $[\mathrm{Z}/\mathrm{H}] \unsim -1.32\,\mathrm{dex}$) on a near-radial trajectory, forming the NE shell caustic system (Shell~6 and the adjacent outer Shell~7 in \citealt{Schiminovich1995}) at $R \unsim 4.8\,R_{\mathrm{e}}$ without contributing gas to the central starburst, consistent with the central \mbox{H\,\textsc{i}} cavity and absence of \mbox{H\,\textsc{i}} across Shells~6 and 7 reported by \citet{Schiminovich1995}.
\end{description}

Both scenarios are robust and fully consistent with our data. Scenario A is preferred because it links the timing of the CKC starburst peak ($4\text{--}7\,\mathrm{Gyr}$ lookback) with the dynamical phase-mixing longevity of shell caustics in an isolated field halo. Scenario B provides a strict separation between nuclear chemical enrichment and outer halo assembly. High-resolution neutral hydrogen ($\mathrm{H\,I}$) gas mapping and a deeper space-based imaging of the complete shell system, accompanied by equally deeper spectroscopy will provide the ultimate test to distinguish between these two pathways.

\section{Conclusions}
\label{summ}
In this work, we have performed a comprehensive chemo-dynamical study and mass modelling of NGC~2865, leveraging wide-field VLT/MUSE IFU mosaic datacubes and high-resolution \textit{HST}/ACS F606W imaging data. By combining p\textsc{pxf} full-spectrum spectral fitting (using \textsc{emiles} and s\textsc{miles} stellar population templates) with \textsc{\textsc{mge}} surface brightness modelling and Bayesian \textsc{\textsc{jam}} analysis, we have mapped the 2D LOS stellar and ionised gas kinematics, stellar population parameters, star formation histories, and DM halo structure across the galaxy out to $4.8\,R_e$ ($\sim 10\text{ kpc}$).

Our key findings are summarised as follows:

\begin{enumerate}
    \item \textbf{Chemo-dynamical spatial differentiation}: We have identified three physically distinct regions in NGC~2865 which are:
    \begin{itemize}
        \item \textbf{The central kinematic component ($r < 0.3\,R_e$ / $r < 0.65\text{ kpc}$)}: Characterised by a fast, co-rotating nuclear disc with a prominent central velocity dispersion drop ($\sigma = 159.9 \pm 2.43\text{ km s}^{-1}$), co-spatial with concentrated $\mathrm{H}\alpha$ emission. This region is characterised by a young light-weighted age ($9.43 \pm 0.02\text{ Gyr}$; dropping to $1\text{--}2\text{ Gyr}$ in the core), super-solar metallicity ($[\mathrm{Z/H}]_{\mathrm{M}} = +0.17 \pm 0.01\text{ dex}$), solar $\alpha$-element abundance ($[\alpha/\mathrm{Fe}] = +0.03 \pm 0.15\text{ dex}$), and a depressed stellar mass-to-light ratio ($M_*/L_V = 3.20$). The star formation history reveals a secondary, prolonged post-starburst event peaking between lookback times $t \unsim 4\text{--}7\text{ Gyr}$, with low-level residual activity persisting down to $t < 2\text{ Gyr}$.
        \item \textbf{The main host envelope ($1\text{--}2\,R_e$)}: This region has a high velocity dispersion ($\sigma = 168.1 \pm 4.26\text{ km s}^{-1}$), high mass-to-light ratio ($M_*/L_V = 5.53$), and an ancient, coeval stellar population ($\text{mass-weighted age} = 10.12 \pm 0.02\text{ Gyr}$) with mild $\alpha$-enhancement ($[\alpha/\mathrm{Fe}] = +0.19 \pm 0.15\text{ dex}$) typical of a rapid, ancient starburst ($t > 10\text{ Gyr}$, $z \ge 2$) that quenched early.
        \item \textbf{The northeast stellar shell debris ($R \sim 4.8\,R_e$ / $R \sim 10\text{ kpc}$)}: Located in the extreme outer halo, the shell caustic is blueshifted ($V_{\mathrm{los}} - V_{\mathrm{sys}} = -89.01 \pm 13.05\text{ km s}^{-1}$) with respect to the galaxy core and dynamically cold ($\sigma = 77.7 \pm 20.8\text{ km s}^{-1}$). It is composed of an ancient ($10.07 \pm 0.04\text{ Gyr}$), extremely metal-poor ($[\mathrm{Z/H}]_{\mathrm{M}} = -1.32 \pm 0.07\text{ dex}$), solar $[\alpha/\mathrm{Fe}]$ ($+0.01 \pm 0.15\text{ dex}$) stellar population, characteristic of single-epoch accretion of an evolved dwarf satellite.
    \end{itemize}

    \item \textbf{Dynamical mass distribution and Dark Matter halo constraints}:
    \begin{itemize}
        \item We find a near-isotropic global velocity anisotropy ($\beta_z = 0.093 \pm 0.002$) from our Bayesian axisymmetric \textsc{jam} dynamical modelling.
        \item The stellar initial mass function mismatch parameter ($\alpha_{\mathrm{IMF}} = 0.766 \pm 0.002$) confirms that a standard, light Chabrier-like IMF normalisation is preferred in NGC~2865.
        \item The enclosed dark matter fraction increases steeply from a baryon-dominated core ($f_{\mathrm{DM}}[\le 1\,R_e] = 28.05\%$; $M_{\mathrm{tot}}[\le 1\,R_e] = 4.09 \times 10^{10}\,M_\odot$) to a dark-matter-dominated outer envelope ($f_{\mathrm{DM}}[\le 4.8\,R_e] = 73.08\%$; $M_{\mathrm{tot}}[\le 4.8\,R_e] = 2.88 \times 10^{11}\,M_\odot$). We find an elevated halo scale factor ($\gamma_{\mathrm{DM}} \unsim 3.59$) which traces the enhancement of the central dark matter concentration, likely driven by merger-induced adiabatic halo contraction or unrelaxed non-equilibrium outer dynamics.
    \end{itemize}

    \item \textbf{Nature of the disrupted satellite}:
    \begin{itemize}
        \item Our \textsc{mge} photometric decomposition reveals that the outer shell system accounts for $3.7\%$ of the total host luminosity, corresponding to a stripped shell stellar mass of $M_{*,\mathrm{shell}} \approx 2.83 \times 10^9\,M_\odot$. Accounting for tidal mass loss into the background halo (stripping fraction $f_{\mathrm{strip}} \unsim 30\%\text{--}60\%$), we derive a total progenitor stellar mass of $M_{*,\mathrm{sat}} \unsim (4.72\text{--}7.08) \times 10^9\,M_\odot$, implying a pre-merger stellar mass ratio of $\mu_* \unsim 1{:}20\text{ to }1{:}12$.
        \item Kinematic mass scale estimators ($S_{0.5} = 94.9\text{ km s}^{-1}$) applied to the shell caustic independently yield $M_{*,\mathrm{sat}} \unsim (3.6\text{--}7.1) \times 10^9\,M_\odot$, in full agreement with the photometric estimate.
        \item Factoring in the satellite's expected cold gas fraction ($f_{\mathrm{gas}} \unsim 0.25\text{--}0.40$), the total pre-collision baryonic mass increases to $M_{\mathrm{bary,sat}} \unsim (6.6\text{--}12.7) \times 10^9\,M_\odot$, elevating the interaction to an intermediate baryonic merger ratio of $\mu_{\mathrm{baryonic}} \sim 1{:}14\text{ to }1{:}7$.
    \end{itemize}

    \item \textbf{Evolutionary Assembly Pathways}:
    \begin{itemize}
        \item We rule out dry major mergers (which flatten metallicity gradients and destroy cold shell caustics), pure internal secular evolution (incapable of forming torqued CKCs or shell caustics), and pre-enriched satellite accretion (disproven by the mass-metallicity relation).
        \item The observed chemo-dynamical structure of NGC~2865 is adequately explained by a single gas-rich (wet) intermediate minor merger which happened $\sim 4\text{--}7\text{ Gyr}$ ago, although a two-stage sequential assembly mode is also plausible. During orbital decay, the companion's dissipative gas reservoir lost angular momentum and funnelled into the nuclear core ($r < 0.3\,R_e$), fueling an extended, closed-box starburst. Over a period of $\unsim 2\text{--}3.5\text{ Gyr}$, SNe~Ia  enriched the central interstellar medium with iron, suppressing $[\alpha/\mathrm{Fe}]$ down to solar values while elevating total metallicity to super-solar levels. Simultaneously, the collisionless satellite stars phase-wrapped at orbital apocentres to form the unrelaxed, metal-poor outer shell caustics.
    \end{itemize}
\end{enumerate}

\section*{Data Availability}
The reduced MUSE data that support the findings of this study are
available in the ESO Science Archive at http://archive.eso.org/cms.
html and can be accessed with programme ID~106.2155.
The \textit{HST} data underlying this article are available in the Mikulski Archive for Space Telescopes (MAST) at \url{https://dx.doi.org/10.17909/w3am-2n70}. These observations are associated with \textit{HST} program GO~9399.

\section*{Acknowledgements}
We thank the reviewer for their thorough and constructive comments, and suggestions that improved the paper.
SIL is supported in part by the National Research Foundation (NRF) of South Africa (CPRR240414214079). Any opinion, finding, and conclusion or recommendation expressed in this material is that of the author(s), and the NRF does not accept any liability in this regard. 
This research is based  on observations made with ESO Telescopes at the La Silla Paranal Observatory under programme ID 106.2155. 
This research is based  on observations made with the NASA/ESA Hubble Space Telescope, obtained from the Mikulski Archive for Space Telescopes (MAST). STScI is operated by the Association of Universities for Research in Astronomy, Inc., under NASA contract NAS5-26555. This work is based on observations that are associated with programme GO9399.
This research used Astropy\footnote{http://www.astropy.org}, a community-developed core Python package for Astronomy \citep{Astropy2013, Astropy2018}.
This research has made use of the NASA/IPAC Extragalactic Database (NED), 
which is funded by the National Aeronautics and Space Administration and operated by the California Institute of Technology.
This research has made use of \texttt{TOPCAT},\footnote{http://www.starlink.ac.uk/topcat/} \citep{Taylor2005}.
%%%%%%%%%%%%%%%%%%%%%%%%%%%%%%%%%%%%%%%%%%%%%%%%%%

%%%%%%%%%%%%%%%%%%%% REFERENCES %%%%%%%%%%%%%%%%%%

% The best way to enter references is to use BibTeX:

\bibliographystyle{mnras}
\bibliography{NGC2865} % if your bibtex file is called example.bib

%%%%%%%%%%%%%%%%% APPENDICES %%%%%%%%%%%%%%%%%%%%%
\appendix

\section{Lick Line-Strength Index Verification}
\label{app:lick_indices}

\begin{figure*}
    \centering
    \includegraphics[width=\textwidth]{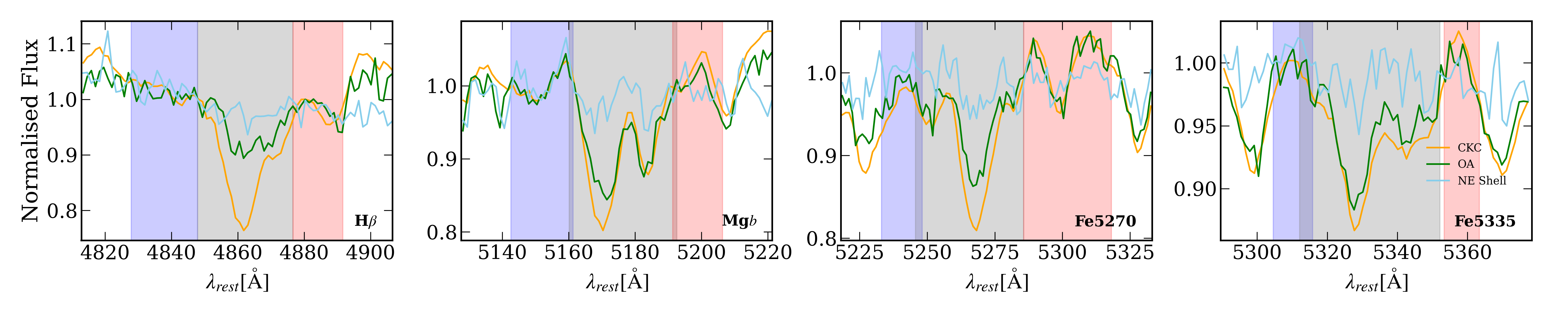}
    \caption{Zoomed-in comparison of the normalised, emission-subtracted 1D spectra extracted from the CKC (orange), outer annulus (OA; green), and NE stellar shell (light blue) across the four Lick/IDS spectral indices used in our line-strength verification: $\mathrm{H}\beta$, $\mathrm{Mg}\,b$, $\mathrm{Fe5270}$, and $\mathrm{Fe5335}$ (left to right), plotted in the rest frame. In each panel, the grey shaded region denotes the central feature bandpass, while the blue and red shaded regions indicate the blue and red pseudo-continuum sidebands defined by \citet{Worthey1994} and \citet{Trager1998}. All four features fall cleanly blueward of the strong telluric OH airglow emission redward of $5500\,\text{\AA}$ and confirm progressively weaker absorption from the CKC to the OA and NE shell.}
    \label{fig:lick_spectra}
\end{figure*}

In the low surface brightness regime of the north-eastern (NE) stellar shell ($R \sim 4.8\,R_{\mathrm{e}}$), full-spectrum stellar population fitting can be susceptible to degeneracies between the continuum shape and the multiplicative Legendre polynomial adopted in p\textsc{pxf}, as well as residual telluric OH airglow emission redward of $\lambda \approx 5500\,\text{\AA}$. To verify that the old, metal-poor stellar population inferred for the NE shell is driven by genuine photospheric absorption rather than continuum-fitting artefacts, we performed an independent Lick/IDS absorption line-strength analysis on the three aperture-extracted, nebular emission-subtracted spectra: the central kinematic component (CKC; $r < 0.3\,R_{\mathrm{e}}$), the outer main-body annulus (OA; $1\,R_{\mathrm{e}} < r < 2\,R_{\mathrm{e}}$), and the NE shell ($R \sim 4.8\,R_{\mathrm{e}}$).

Using the standard bandpass definitions of \citet{Worthey1994} and \citet{Trager1998}, we measured the age-sensitive $\mathrm{H}\beta$ index together with $\mathrm{Mg}\,b$, $\mathrm{Fe5270}$, and $\mathrm{Fe5335}$ from the emission-cleaned spectra after matching the spectral resolution to the Lick/IDS system and accounting for stellar velocity dispersion broadening. Uncertainties were derived via Monte Carlo perturbations of each spectrum using its associated noise array. From the three metallicity-sensitive features, we constructed the composite metallicity indicator of \citet{Thomas2003}:
\begin{equation}
[\mathrm{MgFe}]' = \sqrt{\mathrm{Mg}\,b \times (0.72\,\mathrm{Fe5270} + 0.28\,\mathrm{Fe5335})},
\label{eq:mgfe_prime}
\end{equation}
which is virtually insensitive to variations in $[\alpha/\mathrm{Fe}]$. Importantly, all four constituent features and their adjoining pseudo-continua lie within $\lambda_{\mathrm{rest}} \approx 4827\text{--}5363\,\text{\AA}$, completely blueward of the strong night-sky OH emission bands while relying on narrow, local continuum sidebands that eliminate broad-band polynomial degeneracies.

Fig.~\ref{fig:lick_spectra} compares the normalised, emission-subtracted spectra across the $\mathrm{H}\beta$, $\mathrm{Mg}\,b$, $\mathrm{Fe5270}$, and $\mathrm{Fe5335}$ bandpasses for all three apertures. Despite the lower signal-to-noise ratio ($\mathrm{S/N}$) of the NE shell spectrum, all four absorption features are visibly shallower than in both the CKC and OA, directly driving its lower equivalent widths. Specifically, we measure $\mathrm{H}\beta = 2.35 \pm 0.05\,\text{\AA}$ and $[\mathrm{MgFe}]' = 3.18 \pm 0.03\,\text{\AA}$ for the CKC; $\mathrm{H}\beta = 1.90 \pm 0.10\,\text{\AA}$ and $[\mathrm{MgFe}]' = 2.15 \pm 0.05\,\text{\AA}$ for the OA; and $\mathrm{H}\beta = 1.20 \pm 0.20\,\text{\AA}$ and $[\mathrm{MgFe}]' = 1.14 \pm 0.22\,\text{\AA}$ for the NE shell.

\begin{figure}
    \centering
    \includegraphics[width=\columnwidth]{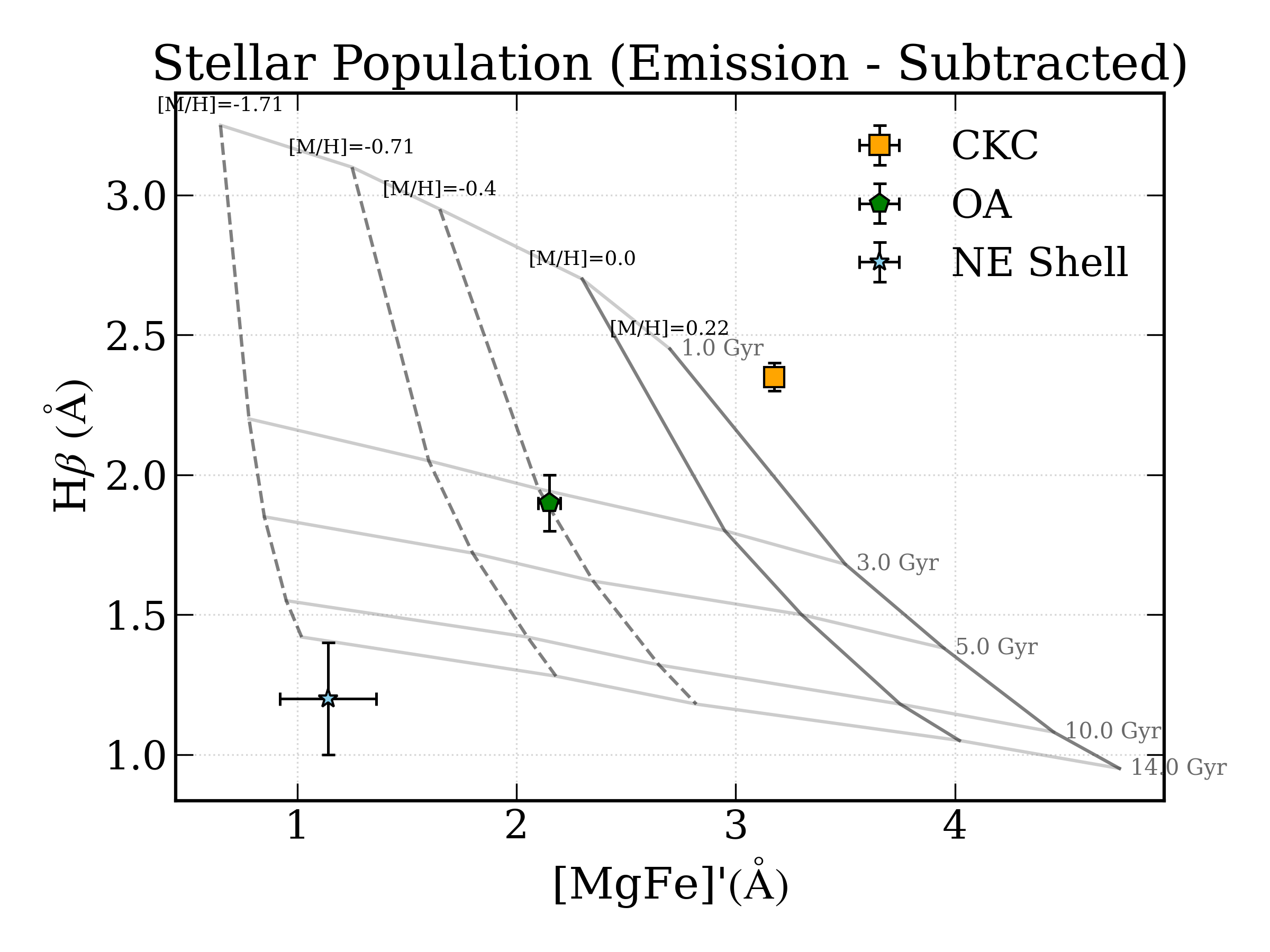}
    \caption{Emission-corrected $\mathrm{H}\beta$ versus $[\mathrm{MgFe}]'$ diagnostic diagram for the aperture-extracted spectra of the CKC (orange square), outer annulus (OA; green pentagon), and NE stellar shell (light blue star), with $1\sigma$ uncertainties derived from Monte Carlo simulations. Overlaid is the \citet{Vazdekis2010} MILES SSP model grid spanning ages of $1.0, 3.0, 5.0, 10.0,$ and $14.0\,\mathrm{Gyr}$ (solid grey iso-age contours) and total metallicities $[\mathrm{M/H}] = -1.71, -0.71, -0.40, 0.00,$ and $+0.22\,\mathrm{dex}$ (dashed/solid iso-metallicity tracks). The NE shell is clearly separated from both the young, metal-rich CKC and intermediate-age OA, confirming its old, metal-poor stellar population.}
    \label{fig:lick_grid}
\end{figure}

In Fig.~\ref{fig:lick_grid}, we project these measurements onto the single stellar population (SSP) model grid of \citet{Vazdekis2010} spanning ages of $1.0\text{--}14.0\,\mathrm{Gyr}$ and total metallicities $[\mathrm{M/H}] = -1.71$ to $+0.22\,\mathrm{dex}$. The three structural regions occupy distinct, well-separated loci in the $\mathrm{H}\beta\text{--}[\mathrm{MgFe}]'$ plane: the CKC sits in the young ($\sim 1.5\text{--}2\,\mathrm{Gyr}$), metal-rich ($[\mathrm{M/H}] > +0.22$) regime; the OA lies at intermediate age ($\sim 3\text{--}4\,\mathrm{Gyr}$) and moderately subsolar metallicity ($[\mathrm{M/H}] \approx -0.4$); and the NE shell falls unambiguously in the old ($\gtrsim 10\text{--}14\,\mathrm{Gyr}$), metal-poor ($[\mathrm{M/H}] \lesssim -1.0$) corner of the diagnostic grid, even when accounting for its larger measurement uncertainties. This complementary cross-check validates our full-spectrum fitting results and reinforces an accretion scenario in which the NE shell comprises tidally stripped, metal-poor satellite debris phase-wrapped at large radius, whereas the young, metal-rich CKC formed \emph{in situ} from centrally funnelled gas during the interaction.

%%%%%%%%%%%%%%%%%%%%%%%%%%%%%%%%%%%%%%%%%%%%%%%%%%

% Don't change these lines
\bsp	% typesetting comment
\label{lastpage}
\end{document}